\documentclass[hidelinks,onefignum,onetabnum]{siamart251216}

\usepackage{booktabs}
\usepackage{algpseudocode}

\algrenewcommand{\algorithmiccomment}[1]{\hfill\textit{\footnotesize #1}}
\usepackage{amssymb}
\usepackage{caption}
\usepackage{subcaption}
\usepackage{microtype}
\usepackage{siunitx}
\usepackage{xurl}
\usepackage[section]{placeins}
\makeatletter
\newcommand{\needlines}[1]{\par\penalty-100\begingroup
  \dimen@=#1\baselineskip \dimen@ii=\pagegoal \advance\dimen@ii-\pagetotal
  \ifdim\dimen@>\dimen@ii \ifdim\dimen@ii>\z@ \vfil\fi \break\fi\endgroup}
\makeatother

\headers{Differentiable Hybrid Global Optimization}{Utkarsh, Pandey, Edelman, and Rackauckas}

\title{GPU-Accelerated Differentiable Hybrid Global Optimization for Inverse Problems\thanks{The first two authors contributed equally to this work.}}

\author{Utkarsh Utkarsh\thanks{MIT CSAIL, Cambridge, MA
  (\email{utkarsh5@mit.edu}).}
\and Aditya Pandey\thanks{BIT Mesra, Ranchi, India
  (\email{adityapand3y666@gmail.com}).}
\and Alan Edelman\thanks{MIT CSAIL, Cambridge, MA
  (\email{edelman@mit.edu}).}
\and Christopher Rackauckas\thanks{MIT CSAIL, Cambridge, MA; JuliaHub;
  Pumas-AI (\email{crackauc@mit.edu}).}}

\ifpdf
\hypersetup{
  pdftitle={GPU-Accelerated Differentiable Hybrid Global Optimization for Inverse Problems},
  pdfauthor={Utkarsh Utkarsh, Aditya Pandey, Alan Edelman, and Christopher Rackauckas}
}
\fi

\begin{document}

\maketitle

\begin{abstract}
Estimating the parameters of a differential equation model from data is
usually a non-convex global optimization problem, on which gradient-based
methods converge to a local minimum near their starting point. Particle Swarm
Optimization (PSO) parallelizes well on GPUs, but existing GPU
implementations require the objective to be hand-written as a CUDA kernel. We
present a hybrid of PSO and gradient-based local search in which the
objective is ordinary Julia code and the GPU kernels are generated
automatically. Because kernel generation composes with automatic
differentiation, the best points found by the swarm warm-start a local
search, either a projected L-BFGS that runs inside the GPU kernel or, for
least-squares objectives, Levenberg--Marquardt. The same code runs on NVIDIA,
AMD and Apple GPUs and can call GPU-compatible libraries such as differential
equation solvers. On a Neural ODE fit, the local search more than halves the
median loss of the swarm alone. On the $86$-parameter BioPreDyn-bench B5
signaling model, the hybrid reaches a cost below the published reference
value in every one-hour run, as does adaptive differential evolution, while
the swarm alone does not. At equal wall-clock time on the BBOB suite, the
hybrid, with a differential-evolution refinement of the swarm, solves $489$
of $510$ problems, against $480$ for adaptive differential evolution, the
best baseline. The software is released open source as
\texttt{ParallelParticleSwarms.jl}.
\end{abstract}

\begin{keywords}
  particle swarm optimization, quasi-Newton methods, GPU computing,
  automatic differentiation, global optimization, inverse problems,
  differentiable programming
\end{keywords}

\begin{MSCcodes}
  90C56, 65K05, 68W10, 65Y05, 65L09
\end{MSCcodes}

\section{Introduction}
\label{section: intro}

Inverse problems for nonlinear differential equations arise across science
and engineering \cite{isakov2006inverse}, and most applications of
Scientific Machine Learning (SciML), such as training Neural Ordinary
Differential Equations (Neural ODEs) \cite{chen2018neural}, Physics-Informed
Neural Networks (PINNs) \cite{raissi2019physics} and Universal Differential
Equations (UDEs) \cite{rackauckas2020universal}, involve solving them. Their
losses are typically non-convex with many local minima
\cite{ye2019optimization, isakov2006inverse}. An optimizer that converges to
the wrong minimum returns a model that does not fit the data, and for PINNs
such training failures have been characterized in detail
\cite{krishnapriyan2021characterizing}.

Gradient-based optimization methods such as stochastic gradient descent and
Adam \cite{kingma2014adam} have shown tremendous success in machine
learning. They scale to models with millions or billions of parameters, and
the convergence of stochastic gradient descent on large, overparameterized
neural networks is well studied \cite{allen2019convergence}. Hybrid SciML models,
which embed neural networks inside differential equations as UDEs do, do
not share these advantages. First, the losses of these models are often
ill-conditioned, because the differential operator enters the loss, and
first-order methods alone train them poorly
\cite{krishnapriyan2021characterizing, rathore2024challenges}. In
practice they reach accurate solutions only with curvature information: Adam
followed by BFGS or L-BFGS \cite{rackauckas2020universal,
rathore2024challenges, murgai2026abm}, quasi-Newton methods such as
self-scaled Broyden \cite{kiyani2025optimizing}, or
preconditioned methods such as SOAP \cite{wang2026gradient}. Second, gradient-based methods are
inherently sequential: each step needs the gradient at the point produced by
the previous step \cite{kingma2014adam, liu1989limited}, so their only
parallelism lies within a single evaluation of the loss. A large network
fills a GPU within one evaluation, but the networks in hybrid models are
often small and are evaluated many times, for instance at every step of an
ODE solver, and leave most of the GPU idle. Quasi-Newton methods such
as L-BFGS \cite{liu1989limited} converge fast, but only to the local minimum
nearest their starting point, and like Adam they follow a single trajectory
that stays in the basin where it started.

How, then, can such models be fitted reliably, and how can a GPU help? A
natural answer is to run the local optimizer from many starting points and
keep the best result. A gradient-based method started inside the right basin
converges quickly \cite{nocedal2006numerical}, so multistart methods, which
combine global sampling with local search
\cite{kucherenko2005application, TSOULOS20102465}, need only one start to
land in the basin of a global minimizer. This moves the difficulty to the
choice of starting points. Uniform samples rarely fall in the global basin of
a multimodal loss, and the number needed grows quickly with the dimension.
Particle swarm methods \cite{488968} address this by moving a population of
candidate points, each guided by its own best point and by the best points
found by the swarm, so that the starts gather in promising regions before
any local search begins \cite{schmitt2015convergence}.

Multistart also exposes the parallelism that a single gradient-based run
lacks. Unlike the steps of a single run, its starts are independent, so their evaluations can run in
parallel, and thousands of starts can be evaluated at once. A typical
approach is to batch the starts as array operations. However, the
updates of multistart and evolutionary methods are dynamic: particles are
compared and replaced, and each local search takes a different number of
iterations and line-search trials. A fixed batched computation is therefore
suboptimal, and the parallelism may not pay off. A similar lesson was learned
for ensembles of ODEs, where batching the solves as array operations in JAX
and PyTorch was $20$ to $100\times$ slower than generating a GPU kernel
specialized to the model and the solver \cite{utkarsh2024automated}. To make
use of the GPU, the optimizer itself has to be designed around the kernel,
with the swarm update, the user's objective and a gradient-based local solver
all running inside it. Existing GPU implementations of PSO
\cite{zhou2009gpu, wang2022cupso} do run inside a kernel, but they are
written in CUDA and require every new objective to be hand-coded, which rules
out objectives defined through high-level libraries such as an ODE solver or
a neural network. Moreover, they do not compose with the domain-specific
solvers that practitioners have developed; in our setting, for example, the
loss should be evaluated with fast GPU ensemble ODE solvers
\cite{utkarsh2024automated}.

In this work, we present a GPU-accelerated hybrid global optimizer that
addresses both issues. A parallel particle swarm explores the landscape and
finds points in the neighborhoods of local minima
\cite{schmitt2015convergence}. These points start gradient-based local
searches, one per particle and all in parallel, either quasi-Newton (L-BFGS)
or, for least-squares objectives, Gauss--Newton-type (Levenberg--Marquardt),
which use curvature information to converge where the swarm alone would
stall. To keep the personal bests spread over many basins, the swarm uses
competitive learning \cite{cheng2015competitive} instead of attraction to a
single global best. On problems where the swarm alone refines its personal
bests too slowly, we also improve each personal best with a
differential-evolution step \cite{zhang2003depso}: a trial point is built from
the differences between other personal bests and replaces the personal best
if it is better. This moves the personal bests closer to the bottom of their
basins before the local phase starts. The user writes the objective in Julia
\cite{bezanson2017julia}, and our implementation automatically generates
fast GPU kernels for both phases through \texttt{KernelAbstractions.jl}
\cite{valentin_churavy_2023_7770454}. Because the kernels are generated
rather than written for one vendor, the same code runs unchanged on NVIDIA,
AMD and Apple GPUs and on multithreaded CPUs. The parallel speedup is
therefore not tied to one vendor's hardware, and practitioners can use it on
whatever hardware they have, from data-center GPUs to a laptop.

Designing the optimizer around the kernel is most demanding in the local
phase. The swarm update is a few vector operations per particle, but each
local search is a complete iterative solver, with a two-loop recursion, a
line search and a history of curvature pairs, that must run inside a single
GPU thread. Code there cannot allocate memory, dispatch dynamically or return
to the host between iterations, and none of the L-BFGS implementations in the
Julia ecosystem met these constraints. We therefore develop an L-BFGS solver
that runs entirely inside one GPU thread, and make kernel generation compose
with forward-mode automatic differentiation, so that its gradients are
computed inside the kernel. Because the method is exposed through the common
\texttt{Optimization.jl} interface \cite{dixit2023optimization}, it works
with the rest of the SciML ecosystem, and switching from an existing
optimizer requires changing a single argument.

To summarize, the key contributions of this work are:
\begin{itemize}
  \item \textbf{A GPU-accelerated hybrid global optimizer that requires no
  hand-written kernels.} The user writes the objective in a high-level
  language, and we generate the kernels for the swarm and the local phase
  automatically for GPUs from several vendors. The swarm uses competitive
  learning, refines the personal bests by differential evolution for problem
  classes that need it, and computes the random pairing of particles inside
  the kernel (\cref{section: hybrid,section: gpu}).
  \item \textbf{Automatic differentiation and quasi-Newton search inside GPU
  kernels.}
  We make kernel generation compose with forward-mode automatic
  differentiation and develop a projected L-BFGS with a Strong Wolfe line
  search that runs within a single GPU thread. We also show why posing the
  local phase as root-finding on $\nabla f = 0$ is unsuitable: it admits
  saddles and maxima and squares the condition number of the problem
  (\cref{section: local_phase,section: rootfinding}). The line search and the
  solver are merged upstream into \texttt{LineSearch.jl} and
  \texttt{Optimization.jl}.
  \item \textbf{Composability with scientific software.} The objective is ordinary
  Julia code and can call GPU-compatible libraries. We demonstrate this on a
  Neural ODE inverse problem whose loss requires an ODE solve
  (\cref{section: nnode}) and on an $86$-parameter signaling-network model
  from BioPreDyn-bench (\cref{section: biopredyn}).
  \item \textbf{A systematic evaluation on the Black-Box Optimization
  Benchmarking (BBOB) suite} \cite{hansen2009bbob}. We compare four PSO
  variants against $13$ established global optimizers at equal wall-clock
  time (\cref{section: bbob}). Ablations separate what the swarm, the refinement
  and the gradients contribute, and scaling studies run the same kernel on
  GPUs from three vendors and on the CPU
  (\cref{section: ablation,section: localsearch_eval,section: scaling}).
  \item \textbf{An open-source implementation,
  \texttt{ParallelParticleSwarms.jl}.}
\end{itemize}

The rest of the paper is organized as follows. \Cref{section: related}
reviews related work and motivates our choice of Julia.
\Cref{section: hybrid} describes the hybrid method, \cref{section: gpu} its
GPU implementation, and \cref{section: local_phase} the kernel-resident local
search. \Cref{section: rootfinding} explains why we do not use a root-finding
formulation. \Cref{section: experiments} presents two inverse problems, a
Neural ODE and BioPreDyn-bench B5, followed by the BBOB comparison, the
ablations and the scaling studies. \Cref{section: conclusion} concludes with
limitations and future work.

\needlines{4}
\section{Related work}
\label{section: related}

\paragraph{Parallel and GPU-accelerated metaheuristics}
PSO \cite{488968} updates each particle independently and couples the
particles only through the best point found so far, which makes it a natural
fit for GPUs \cite{zhou2009gpu, wang2022cupso}. These implementations are
written in CUDA and compile the objective into the same kernel as the swarm
update, so every new objective requires new GPU code. One of our variants
(\cref{section: gpu}) adopts the queue-lock global update of
\cite{wang2022cupso}. Another line of work expresses population methods as
batched array operations in JAX \cite{jax2018github} or PyTorch
\cite{Paszke_PyTorch_An_Imperative_2019}, for instance evosax
\cite{lange2023evosax}, EvoTorch \cite{toklu2023evotorch} and EvoX
\cite{huang2025evox}. This removes the need for hand-written kernels but
requires the objective to be written as array operations in that framework.
For objectives that involve an iterative solver, such as a differential
equation solve, this approach is 20--100$\times$ slower than kernels
generated for the solver itself \cite{utkarsh2024automated}.

\paragraph{Hybrid and multistart global optimization}
A swarm finds promising regions quickly but refines them slowly, because its
particles contract toward the best point found instead of following the
local curvature \cite{schmitt2015convergence, vandenbergh2010convergence,
bonyadi2017pso}. Multistart methods address this by combining global
sampling with local search \cite{kucherenko2005application,
TSOULOS20102465}, and hybrids of PSO with local optimizers have been
proposed on CPUs \cite{fan2007hybrid, li2011hybrid}. Within PSO, the
competitive swarm optimizer \cite{cheng2015competitive} replaces attraction
to a global best with random pairwise competitions in which the loser learns
from the winner, which maintains diversity on multimodal problems. DEPSO
\cite{zhang2003depso} combines PSO updates with differential-evolution steps
on the personal bests. Our swarm phase uses both ideas. CMA-ES and
differential evolution \cite{hansen2001cmaes, storn1997de} are the usual
reference points on the BBOB suite \cite{hansen2009bbob}. Our method is also
a hybrid, but it runs the gradient-based local search of every particle
concurrently on the GPU.

The closest work to ours is ZEUS \cite{soos2026zeus}, a C++ CUDA library in
which a PSO phase seeds BFGS solves running in parallel GPU threads, with
gradients from forward-mode automatic differentiation. Our method differs in
three ways. First, the objective is ordinary Julia code compiled into the
kernel. It can call other GPU-compatible libraries, such as the ODE solvers
of \cref{section: nnode,section: biopredyn}, and its gradients can come from
ForwardDiff or Enzyme. Second, the same source runs on NVIDIA, AMD and Apple
GPUs and on the CPU (\cref{section: scaling}), while ZEUS targets NVIDIA
hardware only. Third, our local phase uses L-BFGS, whose memory per thread
grows as $O(MD)$ instead of the $O(D^{2})$ of the dense inverse-Hessian
approximation in BFGS. For the $86$ parameters of B5 with $M = 10$, this is
$1{,}720$ stored values instead of $7{,}396$. We leave a direct experimental
comparison to future work.

\paragraph{Optimization software}
Widely used global optimization packages, including SciPy
\cite{virtanen2020scipy}, NLopt \cite{johnson2007nlopt}, Optim.jl
\cite{mogensen2018optim}, BlackBoxOptim.jl \cite{Feldt2018},
Metaheuristics.jl \cite{mejiadedios2022metaheuristics} and Evolutionary.jl
\cite{wilde2021evolutionary}, evaluate the objective on the CPU, one call at
a time or across CPU threads. \texttt{Optimization.jl}
\cite{dixit2023optimization} provides a common interface to many of these
packages. Our method uses the same interface, as do the baselines of
\cref{section: bbob}.

\paragraph{Numerical solvers inside GPU kernels}
Our approach relies on generating GPU kernels from high-level code.
\texttt{KernelAbstractions.jl} \cite{valentin_churavy_2023_7770454} compiles
a single Julia kernel definition for several GPU vendors, and
\texttt{DiffEqGPU.jl} builds on it to solve thousands of ODEs within one
kernel, generated automatically from the user's model
\cite{utkarsh2024automated}. Root-finding solvers that work the same way
exist in the Julia ecosystem \cite{pal2026nonlinearsolve}. However, no
minimizer with a quasi-Newton update and a line search was available in this
form, and the projected L-BFGS of \cref{section: local_phase} fills this gap.

\paragraph{Julia as the implementation language}
Our method relies on three properties of Julia \cite{bezanson2017julia}.
First, Julia compiles generic code specialized to the types of its arguments
through LLVM \cite{lattner2004llvm}, so the same user-written loss compiles
into a GPU kernel for NVIDIA, AMD or Apple hardware through
\texttt{KernelAbstractions.jl}. Second, forward-mode automatic
differentiation with dual numbers \cite{revels2016forwarddiff} is ordinary
Julia code. It propagates through the user's loss, including any solver the
loss calls, and works inside a GPU kernel without separate derivative code.
Third, multiple dispatch lets the swarm variants and the local solvers share
one interface and work with the rest of the SciML ecosystem. These
advantages have a cost: the first call to the optimizer incurs a compilation
delay, and code inside a kernel must avoid dynamic allocation and dynamic
dispatch (\cref{section: gpu}).

\section{Methodology}
\label{section: method}

The method always has two phases. In the global phase, a particle swarm
explores the box and records for each particle the best point it has
visited. In the local phase, a local solver is started from each of these
points, one solve per particle, all in parallel, and the best point found by
either phase is returned. The local phase can use any local solver. Our
default is the projected L-BFGS of \cref{section: local_phase}, which runs
inside the GPU kernel and is used on BBOB and the Neural ODE. For
least-squares problems such as B5 (\cref{section: biopredyn}) we use
Levenberg--Marquardt instead, since it works with the Jacobian of the
residuals rather than the gradient of their sum.

\subsection{Problem and hybrid method} \label{section: hybrid}

\paragraph{Problem and notation}
We seek $x^{\star} \in \arg\min_{x \in \Omega} f(x)$ for a differentiable
$f : \mathbb{R}^{D} \to \mathbb{R}$ over a box
$\Omega = [l, u] = \{x : l \le x \le u\}$, where $f$ may have many local
minima. \Cref{tab:notation} collects the symbols used below. Vector
inequalities and the product $\odot$ act elementwise, and
$P_{\Omega}(x) = \min(\max(x, l), u)$ denotes the projection onto the box.

\begin{table}[!htbp]
    \centering
    \caption{Notation used in \cref{section: method}.}
    \label{tab:notation}
    \small
    \begin{tabular}{@{}ll@{}}
        \toprule
        Symbol & Meaning \\
        \midrule
        \multicolumn{2}{@{}l}{\emph{Problem}} \\
        $f$, $\nabla f$ & objective on $\mathbb{R}^{D}$ and its gradient (automatic differentiation in-kernel) \\
        $\Omega = [l,u]$ & box of admissible points; $P_{\Omega}$ the projection onto it \\
        $D$ & problem dimension \\
        \addlinespace[2pt]
        \multicolumn{2}{@{}l}{\emph{Swarm phase}} \\
        $n$, $T$ & number of particles; number of swarm iterations \\
        $x_i$, $v_i$ & position and velocity of particle $i$ \\
        $\hat{x}_i$, $\hat{x}$ & personal best of particle $i$; global best of the swarm \\
        $w$, $\beta_p$, $\beta_g$ & inertia; cognitive and social coefficients \\
        $r_p$, $r_g$ & uniform random vectors in $[0,1]^{D}$, redrawn every iteration \\
        $\bar{x}$, $\varphi$ & mean position of the swarm; its weight in the competitive update \\
        $F$, $C_r$ & step and crossover rate of the differential-evolution refinement \\
        \addlinespace[2pt]
        \multicolumn{2}{@{}l}{\emph{Local phase (per particle, one thread)}} \\
        $x_k$, $g_k$ & iterate and gradient $\nabla f(x_k)$ at local iteration $k$ \\
        $s_k$, $y_k$ & curvature pair $x_{k+1} - x_k$ and $g_{k+1} - g_k$ \\
        $\mathcal{S}, \mathcal{Y}$ & stored curvature pairs, oldest first; at most $M$ \\
        $H_k$ & inverse-Hessian approximation implied by the stored pairs \\
        $p_k$, $\alpha_k$ & search direction and accepted step length \\
        $\bar\alpha$ & largest step along $p_k$ that stays in $\Omega$ \\
        $M$, $K$, $\tau$ & history length; iteration cap; projected-gradient tolerance \\
        $\varepsilon$ & machine epsilon of the working precision \\
        \addlinespace[2pt]
        \multicolumn{2}{@{}l}{\emph{Line search}} \\
        $\phi(\alpha)$, $\phi'(\alpha)$ & $f(x_k + \alpha p_k)$ and its slope $\nabla f(x_k + \alpha p_k)^{T} p_k$ \\
        $c_1$, $c_2$ & Wolfe constants, $0 < c_1 < c_2 < 1$ \\
        $N_b$, $N_z$ & iteration caps of the bracketing and zoom phases \\
        \bottomrule
    \end{tabular}
\end{table}

\paragraph{Swarm phase}
Particle $i$ carries a position $x_i$, a velocity $v_i$, and its personal
best $\hat{x}_i$, the lowest-$f$ point it has visited, and the global best
$\hat{x}$ is the lowest among the $\hat{x}_i$. Every iteration moves every
particle by the standard update \cite{488968}
\begin{align}
v_i &\gets w\, v_i + \beta_p\, r_p \odot (\hat{x}_i - x_i)
             + \beta_g\, r_g \odot (\hat{x} - x_i), \label{eq:pso_v}\\
x_i &\gets P_{\Omega}(x_i + v_i), \label{eq:pso_x}
\end{align}
with $r_p, r_g \sim \mathcal{U}(0,1)^{D}$ drawn afresh each iteration, and
$\hat{x}_i$ is replaced by $x_i$ whenever $f(x_i) < f(\hat{x}_i)$. The
default coefficients are $\beta_p = \beta_g = 1.4962$ and $w = 0.7298$
\cite{clerc2002particle}, which may optionally be decreased by a constant
factor in every iteration. The projection in (\ref{eq:pso_x}) keeps the
positions within $\Omega$, and any further constraints are handled by a
penalty added to $f$ \cite{parsopoulos2002particle}. The updates are
independent across particles, and only $\hat{x}$ couples them.

\paragraph{Competitive swarm with refined personal bests}
Since the standard update draws every particle toward $\hat{x}$, the swarm
tends to contract into a single basin, and the personal bests which seed the
local phase contract along with it (\cref{section: ablation}). The swarm of
the hybrid therefore uses \emph{competitive learning}
\cite{cheng2015competitive}, in which every iteration divides the swarm into
random pairs. Within a pair $(i, j)$, the particle with the lower $f$ at its
current position wins and retains its position and velocity, while the loser, say $i$, learns from the winner and from the mean position
$\bar{x} = \frac{1}{n} \sum_{k} x_k$ of the swarm,
\begin{equation}
v_i \gets r_0 \odot v_i + r_1 \odot (x_j - x_i)
       + \varphi\, r_2 \odot (\bar{x} - x_i), \label{eq:cso_v}
\end{equation}
followed by (\ref{eq:pso_x}), with $r_0, r_1, r_2 \sim \mathcal{U}(0,1)^{D}$
and $\varphi = 0.05$. Ties are resolved in favor of the particle with the
lower index, a non-finite cost always loses, and when $n$ is odd one
particle does not take part, so half of the swarm moves in each iteration. No particle is attracted toward $\hat{x}$, which is retained only
as the result of the swarm phase.

With the option \emph{refinement} \cite{zhang2003depso}, every particle also proposes a differential-evolution trial for its personal best,
\begin{equation}
\begin{gathered}
u_d = \begin{cases}
    \bigl[\hat{x}_a + F\,(\hat{x}_b - \hat{x}_c)\bigr]_d & \text{if } d = d_r \text{ or } \eta_d < C_r,\\
    (\hat{x}_i)_d & \text{otherwise},
\end{cases}
\\
\hat{x}_i \gets P_{\Omega}(u) \quad \text{if } f\bigl(P_{\Omega}(u)\bigr) \le f(\hat{x}_i),
\end{gathered}
\label{eq:de_trial}
\end{equation}
where $a$, $b$ and $c$ are drawn uniformly from $\{1, \ldots, n\}$, $d_r$ is
a uniformly drawn coordinate which ensures that the trial differs from
$\hat{x}_i$ in at least one coordinate, and $\eta_d \sim \mathcal{U}(0,1)$.
For every trial, $F$ and $C_r$ are redrawn at random from the distributions
given in \cref{app:details}. A trial changes only the personal best and never the position or the
velocity, so the swarm moves by (\ref{eq:cso_v}) alone, while the
personal bests which seed the local phase continue to improve in many basins
at once. With both options, one iteration costs $n/2$ evaluations of $f$ for
the losers and $n$ evaluations for the trials.

\paragraph{Local phase}
After $T$ swarm iterations, a local solver is started from every personal
best $\hat{x}_i$, independently and in parallel. A local solver started in a
basin usually stays in that basin; the swarm helps
because, among many particles, some personal best is likely to lie in the
basin of a global minimizer already, and the local solver takes it to the
bottom. Refinement also works on this convergence inside the basins, without gradients
but at the cost of $n$ evaluations of $f$ per iteration. It is therefore worth
enabling when evaluations are cheap and the landscape is rugged, as on the
BBOB suite. When each evaluation is an ODE solve, as
for the Neural ODE and B5, the local phase does this work in far fewer
evaluations, and we leave refinement off (\cref{section: ablation}). By
default the local solver is the projected L-BFGS of
\cref{section: local_phase}, which converges at a linear rate on smooth,
strongly convex functions \cite{liu1989limited, nocedal2006numerical}, minimizes $f$ itself without the
penalty, and handles the bounds by projection. The method returns the better
of the global best of the swarm and the best local result
(\cref{alg:hybrid_pso}).

\begin{algorithm}[!htbp]
\caption{Hybrid PSO--L-BFGS}
\label{alg:hybrid_pso}
{\small
\begin{algorithmic}[1]
\Require objective $f$ and box $\Omega$; swarm size $n$ and iterations $T$;
    PSO constants $w, \beta_p, \beta_g$; options competitive and refine;
    local-phase parameters $M, K, \tau$
\Ensure $x^{\star}$, the lowest-$f$ point found
\State \textbf{for} $i = 1,\ldots,n$: sample $x_i$ in $\Omega$; $v_i \gets 0$; $\hat{x}_i \gets x_i$
\State $\hat{x} \gets \arg\min_{i} f(\hat{x}_i)$
\For{$t = 1$ to $T$}
    \State \textbf{if} competitive \textbf{then} $\bar{x} \gets \frac{1}{n}\sum_i x_i$; draw a random pairing of the particles \Comment{\cref{section: gpu}}
    \For{each particle $i$, in parallel}
        \If{competitive}
            \State \textbf{if} partner $j$ wins \textbf{then} update $v_i$, $x_i$ by (\ref{eq:cso_v}), (\ref{eq:pso_x}), and $\hat{x}_i$ if $f(x_i) < f(\hat{x}_i)$
            \State \textbf{if} refine \textbf{then} replace $\hat{x}_i$ by the trial (\ref{eq:de_trial}) if it is no worse
        \Else
            \State draw $r_p, r_g \sim \mathcal{U}(0,1)^{D}$
            \State update $v_i$ and $x_i$ by (\ref{eq:pso_v})--(\ref{eq:pso_x})
            \State \textbf{if} $f(x_i) < f(\hat{x}_i)$ \textbf{then} $\hat{x}_i \gets x_i$
        \EndIf
    \EndFor
    \State $\hat{x} \gets \arg\min_{i} f(\hat{x}_i)$ \Comment{parallel reduction}
\EndFor
\For{each particle $i$, in parallel (one GPU thread each)}
    \State $(z_i, \mathrm{status}_i) \gets \textsc{ProjectedLBFGS}(f, \Omega, \hat{x}_i; M, K, \tau)$ \Comment{\cref{alg:plbfgs}}
\EndFor
\State \Return $x^{\star} \gets \arg\min \bigl\{ f(\hat{x}), f(z_1), \ldots, f(z_n) \bigr\}$
\end{algorithmic}
}
\end{algorithm}

\needlines{4}
\subsection{GPU implementation} \label{section: gpu}

\paragraph{Swarm phase}
The parallelization of the PSO divides into three parallel steps. The
stochastic updates (\ref{eq:pso_v})--(\ref{eq:pso_x}) are independent across
particles, the cost function for all particles can be evaluated in parallel,
and the global best in every iteration can be computed with a parallel
prefix reduction \cite{ladner1980parallel}. We write these kernels once in
\texttt{KernelAbstractions.jl} \cite{valentin_churavy_2023_7770454}, which
compiles them together with the objective of the user for NVIDIA, AMD and
Apple GPUs and for multithreaded CPUs. The variants of PSO in
\texttt{ParallelParticleSwarms.jl} combine these operations differently,
trading kernel-launch overhead against synchronization:
\begin{itemize}
    \setlength\itemsep{0.15em}
    \item \texttt{ParallelSyncPSOKernel}: the basic algorithm, which launches
    one kernel per iteration and synchronizes all particles to compute the
    global best, as in \cref{alg:hybrid_pso}. It runs either the standard
    update or the competitive update of \cref{section: hybrid}, optionally
    with refinement. At the start of each iteration the particle array
    is copied to a snapshot on the device, so that both members of a pair, as
    well as the donors $\hat{x}_a, \hat{x}_b, \hat{x}_c$ of
    (\ref{eq:de_trial}), are read from the same state, and the positions are
    reduced to $\bar{x}$. The pairing is computed inside the kernel
    from a random permutation (\cref{app:details}), so that neither a shuffle
    on the host nor a copy of the pairing to the device is needed.
    \item \texttt{ParallelPSOKernel}: a single-kernel implementation in which
    all iterations are fused. With \texttt{global\_update = true}, each
    thread block queues its improving particles in shared memory and updates
    the global best under a lock \cite{wang2022cupso}, in which case the
    global best seen by a particle may lag by part of an iteration.
    \item \texttt{SerialPSO}: a single-threaded CPU implementation of the
    same update, which serves as a reference.
    \item \texttt{HybridPSO}: a swarm followed by a local phase. By default
    the swarm is \texttt{ParallelSyncPSOKernel} with competitive learning. With the L-BFGS of \cref{section: local_phase} it is labelled
    HybridPSO-L-BFGS in the experiments.
\end{itemize}

\paragraph{Local phase}
After the swarm phase, a single kernel is launched over the swarm with one
independent L-BFGS solve per particle, so $n$ particles give $n$ concurrent
solves, and the work is proportional to $nK$, independent of the number of
swarm iterations before it. Gradients within the kernel are computed by the automatic
differentiation backend selected in the problem definition, which by default
is ForwardDiff with dual numbers \cite{revels2016forwarddiff}; Enzyme
\cite{moses2020enzyme, moses2021enzymegpu} may be used instead, and is used
in the BBOB experiments.

\paragraph{Requirements on the objective}
Code inside a GPU kernel can neither allocate memory nor dispatch
dynamically, and an exception aborts the entire launch. The objective must
therefore operate on static arrays, hold its constant parameters in
immutable values rather than non-constant globals, and be differentiable by
the chosen AD backend.
Three BBOB functions (f4, f7 and f10) have no implementation of this kind,
and they are excluded from our experiments.

\subsection{Kernel-resident local search} \label{section: local_phase}

Since the local phase runs inside a GPU kernel with one
thread per particle, the local search can neither allocate, dispatch
dynamically, nor return to the host between iterations, and every loop needs
a fixed bound so that the threads of a warp stay uniform. None of the L-BFGS implementations in the Julia
ecosystem met these constraints: \texttt{Optim.jl} allocates and mutates,
\texttt{NLopt} is a C library, and \texttt{SimpleNonlinearSolve}
\cite{pal2026nonlinearsolve} offers only
root-finders. We therefore developed a projected L-BFGS iteration
(\cref{alg:plbfgs}) with a Strong Wolfe line search (\cref{alg:wolfe}),
which is released as \texttt{SimpleLBFGS} in \texttt{Optimization.jl}, with
the line search in \texttt{LineSearch.jl}.

\paragraph{Projected L-BFGS}
\Cref{alg:plbfgs} states the method as it is run by a single thread. The
starting point is first projected into $\Omega$. In each iteration, the
two-loop recursion \cite[Alg.~7.4]{nocedal2006numerical} forms the direction
$p = -H_k g$ from the stored curvature pairs, which are held in a tuple of
fixed length $M$ so that the recursion unrolls at compile time. Components
of $p$ pointing out of the box at an active bound are set to zero, which
makes the direction feasible, and if the result is not a descent direction,
the history is cleared and the projected steepest-descent direction is used
instead. The line search selects the step, capped at the largest
$\bar\alpha$ for which $x + \alpha p$ remains in $\Omega$ (and at most $2^{16}$), and the new point
is projected into $\Omega$ to remove rounding error. A new curvature pair is
stored only if $y^{T} s > \sqrt{\varepsilon}\,\max(\|s\|\,\|y\|, \varepsilon)$,
and otherwise the history is cleared, which keeps $H_k$ positive definite.
The search terminates once the projected gradient is small,
$\|x - P_{\Omega}(x - g)\|_{\infty} \le \tau$, a test which recognizes
minimizers on the boundary of $\Omega$ as well as in its interior, with
$\tau = \max(\tau_{\mathrm{abs}}, \tau_{\mathrm{rel}}\, r_0)$, where $r_0$ is
the projected-gradient norm at the starting point and
$\tau_{\mathrm{abs}} \ge \sqrt{\varepsilon}$. Every exit returns a status
flag (\textsc{Success}, \textsc{MaxIters} or \textsc{Failure}) rather than
raising an error, since an error on the device would abort the entire kernel
launch.

\begin{algorithm}[!htbp]
\caption{\textsc{ProjectedLBFGS}: L-BFGS on $f$ with box projection, run by one thread for one particle}
\label{alg:plbfgs}
{\small
\begin{algorithmic}[1]
\Require $f$ and $\nabla f$; box $\Omega$; start $x_0$; history
    length $M$; iteration cap $K$; tolerance $\tau$
\Ensure refined point $x$ and a status in $\{\textsc{Success}, \textsc{MaxIters}, \textsc{Failure}\}$
\State $x \gets P_{\Omega}(x_0)$; \ $g \gets \nabla f(x)$; \ $\mathcal{S}, \mathcal{Y} \gets \emptyset$
\For{$k = 1$ to $K$}
    \State \textbf{if} $f(x)$ or $g$ is not finite \textbf{then} \Return $(x, \textsc{Failure})$
    \State \textbf{if} $\|x - P_{\Omega}(x - g)\|_\infty \le \tau$ \textbf{then} \Return $(x, \textsc{Success})$ \Comment{projected gradient vanishes}
    \State $p \gets \Pi_x\bigl(\textsc{TwoLoop}(g, \mathcal{S}, \mathcal{Y})\bigr)$ \Comment{$\Pi_x$ zeroes components leaving $\Omega$ at active bounds}
    \State \textbf{if} $g^{T} p \ge 0$ \textbf{then} $\mathcal{S}, \mathcal{Y} \gets \emptyset$; \ $p \gets \Pi_x(-g)$ \Comment{restart}
    \State \textbf{if} $\|p\|_\infty \le \varepsilon$ \textbf{then} \Return $(x, \textsc{Failure})$
    \State $\bar\alpha \gets \min\bigl(\alpha_{\max}, \max\{\alpha \ge 0 : x + \alpha p \in \Omega\}\bigr)$ \Comment{$\alpha_{\max} = 2^{16}$}
    \State $(\alpha, \mathrm{ok}) \gets \textsc{StrongWolfe}(\phi, \phi', \bar\alpha)$ with $\phi(\alpha) = f(x + \alpha p)$ \Comment{\cref{alg:wolfe}}
    \State \textbf{if not} ok \textbf{then} \Return $(x, \textsc{Failure})$
    \State $x^{+} \gets P_{\Omega}(x + \alpha p)$; \ $g^{+} \gets \nabla f(x^{+})$; \ $s \gets x^{+} - x$; \ $y \gets g^{+} - g$
    \State \textbf{if} $y^{T} s > \sqrt{\varepsilon}\,\max(\|s\|\,\|y\|, \varepsilon)$ \textbf{then} append $(s, y)$, dropping the oldest pair beyond $M$ \textbf{else} $\mathcal{S}, \mathcal{Y} \gets \emptyset$
    \State $x \gets x^{+}$; \ $g \gets g^{+}$
\EndFor
\State \textbf{if} $f(x)$ or $g$ is not finite \textbf{then} \Return $(x, \textsc{Failure})$
\State \Return $(x, \textsc{Success})$ \textbf{if} $\|x - P_{\Omega}(x - g)\|_\infty \le \tau$ \textbf{else} $(x, \textsc{MaxIters})$
\Statex
\Function{TwoLoop}{$g, \mathcal{S} = (s_1,\ldots,s_m), \mathcal{Y} = (y_1,\ldots,y_m)$} \Comment{\cite[Alg.~7.4]{nocedal2006numerical}}
    \State $q \gets g$
    \For{$j = m$ down to $1$}
        \State $\rho_j \gets 1 / (y_j^{T} s_j)$; \ $a_j \gets \rho_j\, s_j^{T} q$; \ $q \gets q - a_j\, y_j$
    \EndFor
    \State $r \gets q$ \textbf{if} $m = 0$ \textbf{else} $\bigl(s_m^{T} y_m / y_m^{T} y_m\bigr)\, q$ \Comment{initial scaling $H^{0}_k$}
    \For{$j = 1$ to $m$}
        \State $b \gets \rho_j\, y_j^{T} r$; \ $r \gets r + (a_j - b)\, s_j$
    \EndFor
    \State \Return $-r$
\EndFunction
\end{algorithmic}
}
\end{algorithm}

\paragraph{Strong Wolfe line search}
Given a point $x$, a descent direction $p$ and the step cap $\bar\alpha$, the
line search looks for a step $\alpha \in (0, \bar\alpha]$ that satisfies the
Strong Wolfe conditions
\begin{align}
f(x + \alpha p) &\leq f(x) + c_1 \alpha\, \nabla f(x)^{T} p, \label{eq:armijo}\\
|\nabla f(x + \alpha p)^{T} p| &\leq c_2 |\nabla f(x)^{T} p|, \label{eq:curv}
\end{align}
with $0 < c_1 < c_2 < 1$. It follows the bracketing and zoom procedure of
\cite[Alg.~3.5--3.6]{nocedal2006numerical}, with cubic interpolation for the
trial step and bisection as a fallback (\cref{alg:wolfe} in \cref{app:details}). A step which
reaches the cap $\bar\alpha$ while $\phi$ is still decreasing is accepted on
(\ref{eq:armijo}) alone, since in that case the step is ended by the box and
not by the shape of $f$, and requiring (\ref{eq:curv}) would reject a step
that decreases $f$. On the GPU, the two phases run for at most $N_b$ and
$N_z$ iterations respectively, $\phi$ and $\phi'$ are computed together in
one evaluation, and the state consists of a few scalars, so nothing is allocated. If no acceptable step is found within these limits, the search
returns a failure flag.

\paragraph{Properties}
The Armijo condition (\ref{eq:armijo}) ensures that every accepted step
decreases $f$ by at least a fixed fraction of the decrease predicted by the linear model, so the local search never moves toward a maximum or up
toward a saddle. The curvature condition (\ref{eq:curv}) implies
$\nabla f(x + \alpha p)^{T} p \ge c_2\, \nabla f(x)^{T} p$, and since
$c_2 < 1$ and $\nabla f(x)^{T} p < 0$, it follows that
$y^{T} s = \alpha \bigl(\nabla f(x + \alpha p) - \nabla f(x)\bigr)^{T} p > 0$.
A step accepted at the cap $\bar\alpha$ need not satisfy (\ref{eq:curv}),
and if its pair fails the curvature test of \cref{alg:plbfgs}, the history
is reset. Together with the curvature test on the stored pairs, this keeps
$H_k$ positive definite, and hence every direction from the two-loop
recursion is a descent direction before the bounds are applied. These
properties do not by themselves guarantee convergence to a stationary point,
as BFGS-type methods may fail to converge on non-convex functions even with
exact line searches \cite{mascarenhas2004bfgs}. In the hybrid, however, this
is of little consequence, because each local search runs for at most $K$
iterations from one of many starting points, and only monotone descent
within the basin in which it starts is required of it.

\paragraph{Cost}
The local phase is a single kernel launch over the swarm. Threads in a warp run
in lockstep, but the number of line-search steps depends on the local geometry
of $f$, so a warp costs as much as its slowest thread,
and this cost is bounded by the caps $N_b$, $N_z$ and $K$. Each iteration
costs one gradient evaluation at the accepted point in addition to the
evaluations made by the line search.

\subsection{Root-finding formulation of the local phase}
\label{section: rootfinding}

A simpler design would reuse a solver that already runs in a kernel. The
only quasi-Newton routine in the Julia ecosystem that compiled into a GPU
kernel was \texttt{SimpleLimitedMemoryBroyden} from
\texttt{SimpleNonlinearSolve} \cite{pal2026nonlinearsolve}, a solver for
nonlinear systems, with which the local phase can be posed as the system
$\nabla f(x) = 0$. This formulation has three problems, the last of which
matters most in practice.

\begin{figure}[!tb]
    \centering
    \begin{minipage}[c]{0.45\linewidth}
        \includegraphics[width=\linewidth]{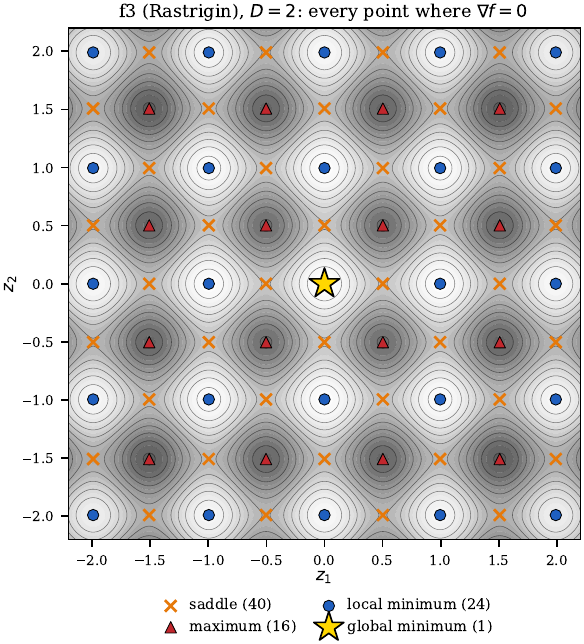}
    \end{minipage}\hfill
    \begin{minipage}[c]{0.52\linewidth}
    \caption{Every stationary point of f3 (separable Rastrigin) in $D = 2$
    on $[-2.2, 2.2]^{2}$, in COCO's coordinates $z$ with the suite's shift
    and $T_{\mathrm{osz}}$, $T_{\mathrm{asy}}$ transforms omitted. Because
    $f_3$ is separable, all solutions of $\nabla f_3 = 0$ can be found
    exactly and classified by the Hessian into $1$ global minimum, $24$
    local minima, $40$ saddles and $16$ maxima. A root-finding local phase
    may converge to any of these $81$ points, whereas a descent method can
    stop only at the $25$ minima, and the one it reaches depends on where
    it is started by the swarm.}
    \label{fig: rastrigin}
    \end{minipage}
\end{figure}

\begin{enumerate}
    \setlength\itemsep{0.15em}
    \item \emph{It characterizes stationary points rather than minima.} The
    equation $\nabla f = 0$ holds at maxima and saddle points as well as at
    minima, and a root-finder has no reason to prefer the minima, of which
    \cref{fig: rastrigin} shows how few there are among the stationary points
    even in two dimensions.
    \item \emph{It does not guarantee descent.} The secant update of Broyden
    is neither symmetric nor positive definite, and its search directions are
    therefore not necessarily descent directions for $f$.
    \item \emph{It squares the condition number.} The line search of a
    root-finder measures progress by the merit function
    $m(x) = \tfrac12\|\nabla f(x)\|^{2}$ instead of $f$. Near a minimizer with
    Hessian $H$, $m$ is close to the quadratic form
    $\tfrac12 (x - x^{\star})^{T} H^{2} (x - x^{\star})$, whose condition
    number is $\kappa(H)^{2}$, so on the Bent Cigar function (f12) a
    condition number of about $10^{6}$ becomes $10^{12}$.
\end{enumerate}
Minimizing $f$ directly, as in \cref{section: local_phase}, avoids all three
of these problems, and the two formulations are compared experimentally in
\cref{section: localsearch_eval}.

\section{Experiments} \label{section: experiments}

We first fit two inverse problems whose loss requires an ODE solve, a Neural
ODE (\cref{section: nnode}) and the BioPreDyn-bench B5 model
(\cref{section: biopredyn}). We then compare the hybrid with established
global optimizers on BBOB (\cref{section: bbob}), separate what the swarm, the
refinement and the gradients contribute (\cref{section: ablation}), examine
the local search (\cref{section: localsearch_eval}), and study scaling and
sensitivity (\cref{section: scaling}).

\subsection{Setup} \label{section: setup}

\begingroup\emergencystretch=2em
The hybrid is implemented in \texttt{ParallelParticleSwarms.jl}, and the line
search of Algorithm~\ref{alg:wolfe} and the solver of
Algorithm~\ref{alg:plbfgs} are merged upstream as
\texttt{StrongWolfeLineSearch} in \texttt{LineSearch.jl} and
\texttt{SimpleLBFGS} in \texttt{Optimization.jl}:
\begin{center}\small
\url{https://github.com/SciML/ParallelParticleSwarms.jl}\\
\url{https://github.com/SciML/LineSearch.jl}\\
\url{https://github.com/SciML/Optimization.jl}
\end{center}
The B5, BBOB and Neural ODE experiments ran on machines with an AMD EPYC~9354
CPU and an NVIDIA Tesla V100 GPU. The controls of
Table~\ref{tab: bbob_controls} and the local-solve, tuning, scaling and
sensitivity runs
(\cref{section: ablation,section: localsearch_eval,section: scaling}) ran on
a Google Colab node with one NVIDIA A100 and $12$ CPU threads, with $5$
trials per function and dimension, and their times are not compared with
those of the other runs. \Cref{app:env} lists the software versions.

The swarm differs between experiments. On BBOB the hybrid uses competitive
learning with refinement, while \texttt{ParallelSyncPSOKernel} and
\texttt{ParallelPSOKernel} use the standard update (\ref{eq:pso_v}). The
hybrid on B5 uses competitive learning without refinement, and the Neural ODE
and the Colab runs use the standard update.\par\endgroup

\subsection{Application: a Neural ODE inverse problem} \label{section: nnode}

Neural ODEs \cite{chen2018neural} are defined by
$\frac{du}{dt} = f_{\theta}(u, t)$ with $f_\theta$ a neural network, and are
trained by solving the initial value problem from $u(t_0)$ and comparing the
trajectory to data, so training is parameter estimation for the ODE. We fit
the spiral dataset of \cite{chen2018neural} ($30$ samples of a cubic
oscillator on $t \in [0, 1.5]$, initial condition $[2, 0]^{\top}$) with a
$12$-parameter network. A single small network gains nothing from a GPU, so
Adam, L-BFGS, SerialPSO and two CPU global optimizers evaluate it on the CPU
through \texttt{SimpleChains.jl}, while the GPU swarms solve the ODEs of many
particles in parallel. Inside the kernel, the forward pass of the network is
written out by hand and checked against \texttt{SimpleChains.jl} at random
inputs.

\begin{figure}[!htbp]
    \centering
    \begin{subfigure}{\linewidth}
        \centering
        \includegraphics[width=0.82\linewidth]{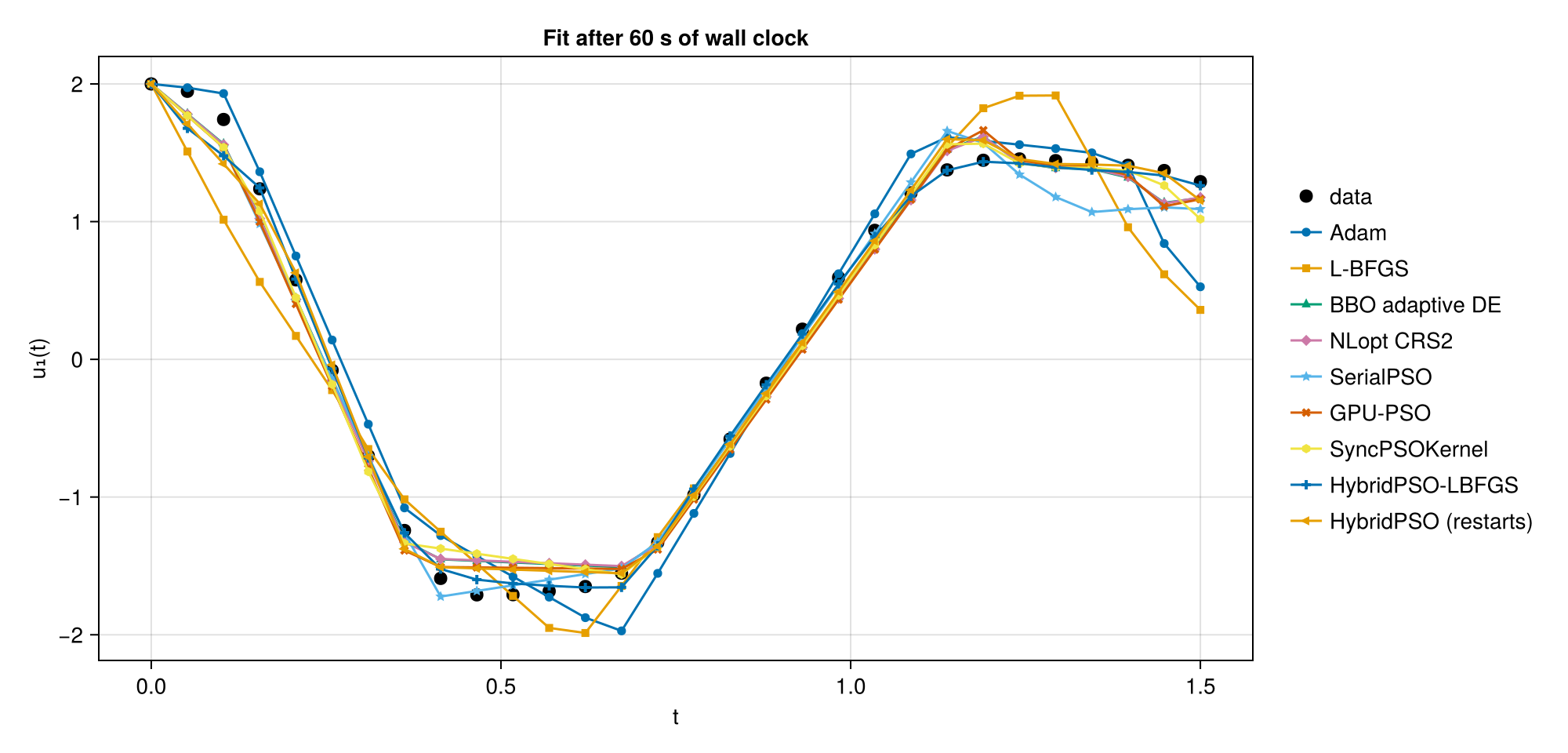}
        \caption{Fitted $u_1(t)$ after $60\,\mathrm{s}$. Black dots are the data.}
        \label{fig: nn_ode_fit}
    \end{subfigure}\par\vspace{8pt}
    \begin{subfigure}{\linewidth}
        \centering
        \includegraphics[width=0.66\linewidth]{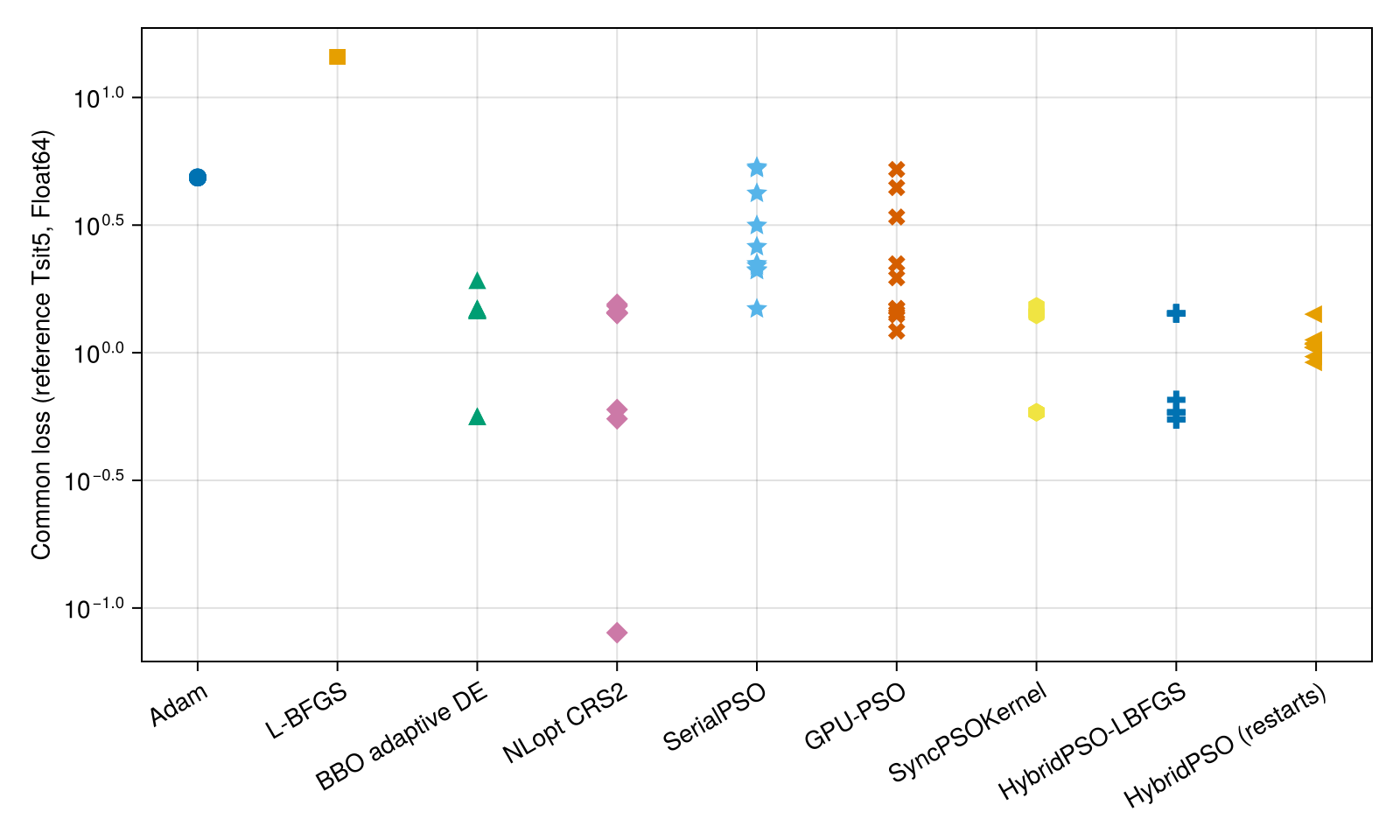}
        \caption{Reference loss of each of the ten runs, log scale.}
        \label{fig: nn_ode_loss}
    \end{subfigure}
    \caption{Spiral Neural ODE under a common $60\,\mathrm{s}$ wall-clock
    budget. }
    \label{fig: nn_ode}
\end{figure}

Every optimizer gets the same $60\,\mathrm{s}$ and is run from ten seeds.
Adam (learning rate $0.05$) and L-BFGS differentiate through the ODE solve
with a quadrature adjoint and start from the same network parameters on every
run. The adaptive differential evolution of BlackBoxOptim and the CRS2 method
of NLopt minimize the same loss over the same box and stop on their own time
limit, and the swarms start from independent random initializations.
Returned parameters are re-scored under one reference loss, Tsit5 in double
precision at tolerance $10^{-10}$, so no method is ranked on the integrator
it trained with. GPU-PSO is a GPU swarm that solves the ODEs of all
particles as one adaptive single-precision ensemble, while \texttt{ParallelSyncPSOKernel} and
HybridPSO-L-BFGS evaluate a fixed-step RK4 loss with $32$ substeps per data
interval inside the kernel; with fewer substeps, the swarm found parameters
that the coarse integrator scored well and the reference did not. The hybrid
adds $10$ L-BFGS steps from every particle to the same swarm. HybridPSO (restarts) runs the same swarm and loss as repeated short runs of
$100$ swarm and $10$ L-BFGS iterations and keeps the best. GPU swarms use
$10{,}000$ particles. SerialPSO uses $512$, since it evaluates one particle
at a time and an iteration already takes $0.5\,\mathrm{s}$; with $10{,}000$
particles it would complete only about $6$ iterations in the budget.

\begin{table}[!htbp]
    \centering
    \caption{Neural ODE spiral fit at a shared $60\,\mathrm{s}$ wall-clock
    budget, ten runs per optimizer. Loss is the common Tsit5/Float64
    residual; lower is better. GPU swarms use $10{,}000$ particles and
    SerialPSO uses $512$. HybridPSO-L-BFGS exceeds the budget by
    $3.2\,\mathrm{s}$.}
    \label{tab:nn_ode_stats}
    \small
    \sisetup{table-format=2.3, table-number-alignment=center}
    \begin{tabular*}{\linewidth}{@{\extracolsep{\fill}}l S S S S[table-format=2.1]@{}}
        \toprule
        Optimizer & {Median loss} & {Best} & {Worst} & {Time (s)} \\
        \midrule
        Adam                  & 4.863  & 4.845  & 4.878  & 60.0 \\
        L-BFGS                & 14.437 & 14.437 & 14.437 & 25.0 \\
        BBO adaptive DE       & 1.435  & 0.549  & 1.874  & 60.0 \\
        NLopt CRS2            & 1.431  & 0.080  & 1.548  & 60.0 \\
        SerialPSO             & 2.416  & 1.485  & 5.342  & 57.6 \\
        GPU-PSO               & 1.730  & 1.215  & 5.225  & 60.4 \\
        ParallelSyncPSOKernel & 1.415  & 0.584  & 1.520  & 60.0 \\
        HybridPSO-L-BFGS      & 0.619  & 0.548  & 1.427  & 63.2 \\
        HybridPSO (restarts)  & 1.066  & 0.917  & 1.416  & 57.4 \\
        \bottomrule
    \end{tabular*}
\end{table}

Table~\ref{tab:nn_ode_stats} and Figure~\ref{fig: nn_ode} report the
results. HybridPSO-L-BFGS reaches the lowest median reference loss, $0.619$,
against $1.42$ for the same swarm without the local phase, $1.43$ for both
CPU global methods, $1.73$ for GPU-PSO, $2.42$ for SerialPSO, $4.86$ for Adam
and $14.44$ for L-BFGS. The local phase thus more than halves the median loss
of the swarm it starts from, at a cost of $2{,}800$ of the $60{,}000$ swarm
iterations. All global optimizers produce trajectories close to the data
(Figure~\ref{fig: nn_ode_fit}), except SerialPSO after $t \approx 1.3$. Adam
and L-BFGS start from a single parameter vector and can only descend from
it: L-BFGS stops after $25\,\mathrm{s}$ at a poor stationary point on every run, so it
has zero spread. Adam is still oscillating when the time runs out, and its narrow range ($4.85$--$4.88$) is the amplitude of that oscillation.
The CPU global methods vary more between seeds; on its best seed CRS2
reaches $0.080$, lower than any run of the hybrid, but its median is no
better than that of the swarm. Restarting the hybrid within the budget gives
$1.07$, so on this objective one long swarm run followed by a single local
phase works better than restarts. At the parameters of its median run,
every optimizer's own loss agrees with the reference within $2.4\%$, except
GPU-PSO, whose single-precision ensemble scores its parameters $15\%$ better
than the reference does.

\subsection{Application: the BioPreDyn-bench B5 signaling model}
\label{section: biopredyn}

As a practical inverse problem, we fit problem B5 of the BioPreDyn-bench
suite \cite{villaverde2015biopredyn}, a logic-based ODE model of
EGF/TNF$\alpha$ signal transduction with $26$ states, each a normalized
($0$--$1$) protein activity, and $86$ unknown parameters: Hill
coefficients $n \in [1, 5]$, half-activation constants
$k \in [0.09, 0.95]$ and rates $\tau \in [0.1, 10]\,\mathrm{h}^{-1}$. Each
state relaxes toward a Hill-type combination of its upstream inputs,
$\dot X = (\text{input combination} - X)\,\tau_X$. The data are taken from
$10$ simulated experiments, each of which combines EGF and TNF$\alpha$
stimulation with PI3K or Raf1 inhibition in a different way, and in which
$6$ states are observed every $2\,\mathrm{h}$ over $30\,\mathrm{h}$ with
noise standard deviation $\sigma = 0.05$. The cost is the weighted least
squares
\[
    J(p) = \sum_{e=1}^{10} \sum_{i=1}^{6} \sum_{j=1}^{15}
    \left( \frac{y_{e,i}(t_j; p) - \tilde y_{e,i,j}}{\sigma} \right)^{2},
\]
over the $15$ samples after $t = 0$. The model, bounds, starting point and
data are taken from the CPU B5 benchmark in SciMLBenchmarks.jl
\cite{scimlbenchmarks_b5}. As the reference we use the best fit reported in
the original study \cite{villaverde2015biopredyn}: its enhanced scatter search
(eSS) reached $J = 3072.5$, after about $16$ hours on the CPU and
$8.8 \times 10^{4}$ evaluations of $J$. The same study gives $J = 4273.7$ at
the nominal parameters, and our implementation of the cost gives $4273.9$
there, so the values of $J$ in this section can be compared directly with the
published ones. Both nominal costs lie far above $N = 900$, the number of
squared residuals in $J$ and its expected value if the nominal parameters
reproduced the data up to the noise. The nominal parameters are therefore not
the minimizer of $J$, and fits below their cost are possible.

Each particle evaluates $J$ in its own GPU thread, integrating the $10$
experiments with the adaptive \texttt{GPUTsit5} of \texttt{DiffEqGPU.jl}, and
the CPU optimizers call the same cost function, for which one evaluation
takes $17.5\,\mathrm{ms}$ on the CPU. \Cref{app:b5} gives the tolerances, the
handling of failed solves and a check against a stiff solver.

As baselines we use the two global optimizers of the CPU B5 benchmark,
adaptive differential evolution from \texttt{BlackBoxOptim.jl}
\cite{Feldt2018}, \texttt{BBO\_adaptive\_de\_rand\_1\_bin}, and controlled
random search from \texttt{NLopt}, \texttt{GN\_CRS2\_LM}. Both start from the
starting point of the benchmark, evaluate one point at a time, and stop on
their own time limit, while the swarms start from uniform samples in the same
box. Each optimizer gets one hour of wall-clock time per run, for $3$ runs,
after an untimed warm-up, and the best cost is recorded at every improvement.
The two GPU swarms use $50{,}000$ particles each and read the clock after
every iteration.

\paragraph{The hybrid on B5}
For the first half hour, HybridPSO runs the competitive swarm of
\cref{section: hybrid} on the GPU with $50{,}000$ particles, and for the
second half hour it runs a local search from each of its $196$ best personal
bests, which lie in many different valleys since the competitive swarm does
not contract to a single point. Refinement is off (\cref{section: ablation}). As $J$ is a sum of
squared residuals, the local solver is Levenberg--Marquardt
\cite{levenberg1944method,marquardt1963algorithm}, which uses the Jacobian of
all $900$ residuals, while L-BFGS only sees the gradient of their sum. In a
preliminary test from the same four swarm points ($J \approx 4602$), L-BFGS
reached $J \approx 3890$ after $15$ minutes and Levenberg--Marquardt
$J \approx 3135$ after $5$ minutes. The $196$ local searches run in parallel
on the CPU threads, using \texttt{LeastSquaresOptim.jl} with Jacobians from
\texttt{ForwardDiff.jl}. The hybrid uses gradients, and the baselines do not.

\begin{table}[!htbp]
    \centering
    \caption{BioPreDyn-bench B5 ($86$ parameters) at a shared one-hour
    wall-clock budget, three runs per optimizer. $J$ is the weighted
    least-squares cost; lower is better. ``At $30$ min'' is the median $J$
    at half the budget, so it shows whether an optimizer was still improving
    in the second half. ``Reached'' counts the runs that reached the eSS
    reference $J = 3072.5$.}
    \label{tab: biopredyn_b5}
    \small
    \sisetup{table-format=4.1, table-number-alignment=center}
    \setlength{\tabcolsep}{4pt}
    \begin{tabular*}{\linewidth}{@{\extracolsep{\fill}}l r S S S c@{}}
        \toprule
        Optimizer & {Particles} & {Median $J$} & {Best $J$} & {At $30$ min} & {Reached} \\
        \midrule
        BBO\_adaptive\_de\_rand\_1\_bin          & {--}       & 2903.3 & 2899.3 & 3201.9 & 3/3 \\
        HybridPSO                                & $50{,}000$ & 2925.7 & 2918.7 & 5910.7 & 3/3 \\
        ParallelPSOKernel               & $50{,}000$ & 3634.0 & 3553.1 & 3983.8 & 0/3 \\
        NLopt.GN\_CRS2\_LM                       & {--}       & 4713.7 & 4380.6 & 4713.7 & 0/3 \\
        ParallelSyncPSOKernel           & $50{,}000$ & 5282.1 & 5206.6 & 5344.5 & 0/3 \\
        \midrule
        eSS \cite{villaverde2015biopredyn}, $\approx 16\,\mathrm{h}$ & {--} & {--} & 3072.5 & {--} & {--} \\
        \bottomrule
    \end{tabular*}
\end{table}

\begin{figure}[!htbp]
    \centering
    \includegraphics[width=\linewidth]{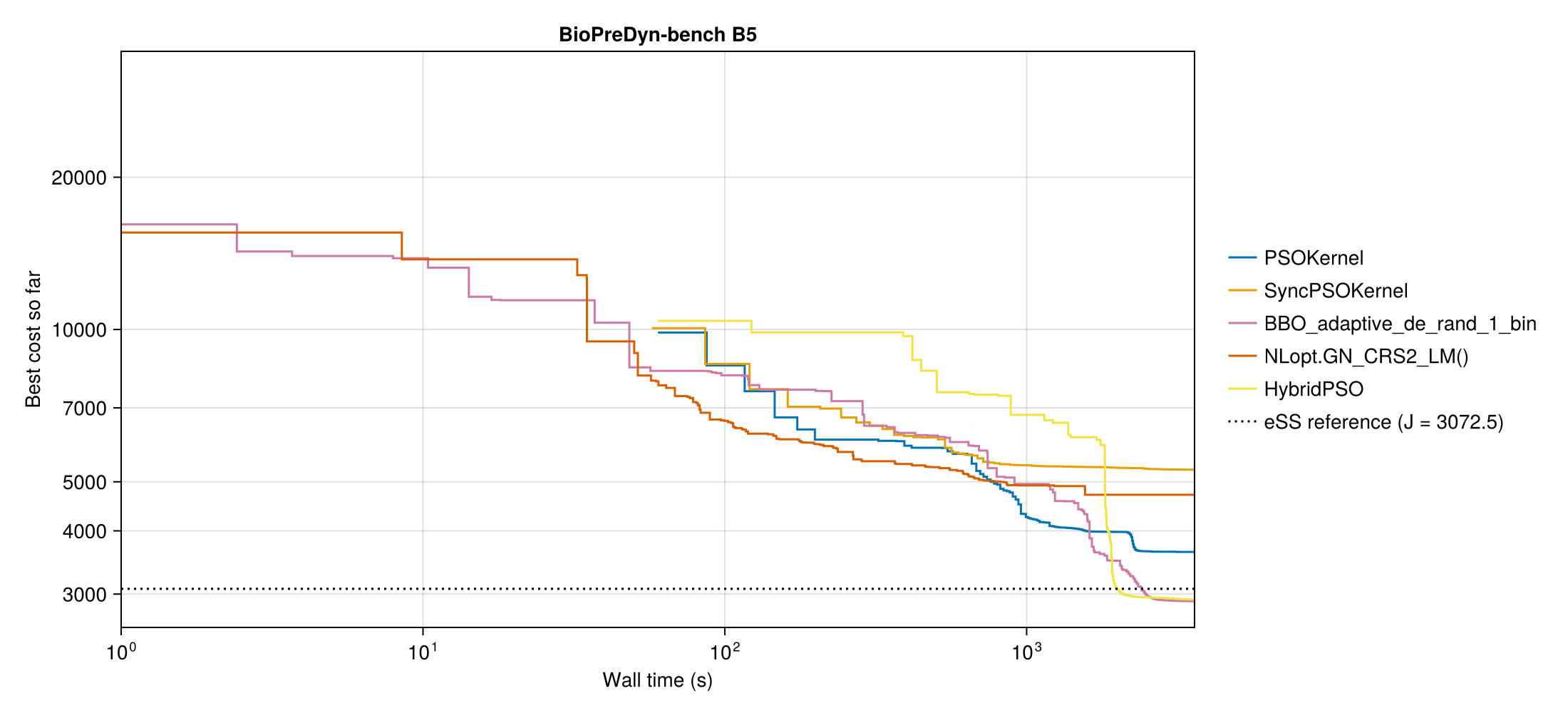}
    \caption{Best cost so far against wall-clock time on BioPreDyn-bench B5,
    median run of each optimizer, both axes logarithmic. The dotted line is
    the eSS reference $J = 3072.5$.}
    \label{fig: biopredyn_b5}
\end{figure}

Table~\ref{tab: biopredyn_b5} and Figure~\ref{fig: biopredyn_b5} report the
results. Only HybridPSO and adaptive differential evolution get below the eSS
reference, and both do so in all three runs. HybridPSO gets there first, after
a median of $2023\,\mathrm{s}$ (about $34$ minutes) against
$2156\,\mathrm{s}$, and ends at a median of $2926$, $23$ above adaptive
differential evolution ($2903$), a difference of less than $1\%$. Both were
still improving slowly when the hour ended, so their final order could change
with a longer budget. The hybrid gets below the reference because of its local phase. After the first half hour its swarm stands at $J = 5911$, higher than any
other optimizer at that point, and the local searches bring it below the
reference within about four minutes. CRS2 and the GPU swarms without a
local phase all end above the reference.

HybridPSO and adaptive differential evolution thus both find a better fit than
the one published for eSS. HybridPSO is also faster: it passes the eSS fit
after about $34$ minutes, against the about $16$ hours reported for eSS in the
original study \cite{villaverde2015biopredyn}.
Even assuming a threefold improvement in serial CPU speed since the original
study, eSS would need more than $5$ hours, about nine times as long as
HybridPSO. This speedup reflects the whole implementation, including a faster
cost function and the use of a GPU, and not the optimizer alone.

\FloatBarrier

\subsection{Comparison with established global optimizers} \label{section: bbob}

\paragraph{Protocol}
We evaluate through the \texttt{Optimization.jl} interface on the BBOB test
suite \cite{hansen2009bbob, BielerBBOB} and follow a reduced form of
the SciML global-optimizer protocol with $D \in \{3,5,10\}$, $10$ trials, and
success rates pooled over dimension. A run succeeds if it reaches
$f < f^{\star} + \Delta f$ with $\Delta f = 10^{-6}$. Objectives are
evaluated in double precision, since BBOB optima are of order $10^{2}$, where
single-precision rounding exceeds the threshold. The GPU
PSO variants of \cref{section: gpu} and \texttt{SerialPSO} are compared
against Nelder--Mead, the CRS2, DIRECT and ESCH methods of \texttt{NLopt},
differential evolution from \texttt{OptimizationEvolutionary.jl},
\texttt{BlackBoxOptim.jl} \cite{Feldt2018}, SciPy and
\texttt{OptimizationMetaheuristics.jl}, simulated annealing (SAMIN), a
genetic algorithm, an evolution strategy, and ECA. As usual on this suite,
the global optimizers use library defaults and are followed by a
Nelder--Mead polish, and Nelder--Mead also runs on its own as a local
control. The settings of the hybrid, including the use of refinement, were
chosen on this suite. Only the $17$ functions with GPU-compatible implementations
(f1--f3, f5--f6, f8--f9, f11--f20) are used, for all methods.

Every optimizer receives the same $6\,\mathrm{s}$ of wall-clock time for
each function, dimension and trial. A run lasts for at most $10^{5}$
iterations, and after a failed run the optimizer is restarted from a fresh
random point until the budget is exhausted. The clock is started before the
setup of the optimizer and covers every restart, and one untimed warm-up per
optimizer, function and dimension keeps compilation out of the reported
times. The CPU optimizers stop at their first evaluation below the target.
Since a GPU kernel cannot read the clock, the GPU swarms are run in chunks of
$20$ iterations, and their best cost is checked between chunks. Each run of
the hybrid consists of up to $2{,}000$ swarm iterations, checked in the same
way, followed by $100$ L-BFGS iterations from the personal bests with
gradients from Enzyme, and if the run misses the target, the entire hybrid
is restarted with a new swarm. The hybrid uses gradients, and every baseline is derivative-free.

All GPU swarms use $50{,}000$ particles. \texttt{SerialPSO} uses $512$
particles on the CPU, since it evaluates one particle at a time and a larger
swarm would complete too few iterations in the budget.

\paragraph{Comparison at equal wall-clock time}
Benchmarks of this kind usually report success against iterations or
function evaluations. We compare only at equal wall-clock time, because an
iteration means a different amount of work for each method: one iteration of
a GPU swarm evaluates the objective at tens of thousands of points, while a
serial baseline evaluates one point or a small population, and an L-BFGS
iteration adds a line search and a gradient by automatic differentiation,
which can cost more than twice the objective. Counting evaluations would not
be a fair comparison either, because the GPU swarms are less efficient per
evaluation by design. They update all particles at once from the state at the
start of the step, so a step uses less information than a serial sweep, in
which each particle sees the moves made before it, and we expect them to need
more evaluations than \texttt{SerialPSO}. In return, the evaluations within a
step run in parallel. Whether this compensates for the lost efficiency on real
hardware, with its launch and synchronization overheads, can only be measured
in wall-clock time. BBOB objectives take
nanoseconds to evaluate, so launch overheads dominate and the suite is a hard
case for the method; the Neural ODE and B5, where one evaluation is an ODE
solve, are the problems it is built for.

\begin{table}[!htbp]
    \centering
    \caption{Problems solved out of $510$ ($17$ GPU-compatible BBOB functions,
    $D \in \{3,5,10\}$, $10$ trials, $\Delta f = 10^{-6}$) with
    $6\,\mathrm{s}$ of wall-clock time per problem, restarts included. The
    last column is the median time to reach the target over the solved
    problems only, not the length of the run. All GPU swarms use
    $50{,}000$ particles; the hybrid uses competitive learning with
    refinement, and the other GPU swarms the standard update.}
    \label{tab: bbob_success}
    \small
    \sisetup{detect-weight=true, detect-family=true}
    \begin{tabular*}{\linewidth}{@{\extracolsep{\fill}}l S[table-format=3.0] S[table-format=1.3] S[table-format=<1.3]@{}}
        \toprule
        Method & {Solved} & {Fraction} & {\shortstack{Median time to solve (s)\\ (solved problems only)}} \\
        \midrule
        HybridPSO-L-BFGS                        & 489 & 0.959 & 0.254 \\
        BBO\_adaptive\_de\_rand\_1\_bin         & 480 & 0.941 & 0.008 \\
        OptimizationMetaheuristics.ECA          & 474 & 0.929 & 0.007 \\
        NLopt.GN\_CRS2\_LM                      & 469 & 0.920 & 0.006 \\
        OptimizationMetaheuristics.DE           & 437 & 0.857 & 0.008 \\
        Optim.SAMIN                             & 433 & 0.849 & 0.066 \\
        OptimizationEvolutionary.DE             & 427 & 0.837 & 0.003 \\
        BBO\_de\_rand\_2\_bin                   & 427 & 0.837 & 0.013 \\
        OptimizationEvolutionary.GA             & 398 & 0.780 & 0.001 \\
        NelderMead                              & 392 & 0.769 & < 0.001 \\
        OptimizationEvolutionary.ES             & 390 & 0.765 & < 0.001 \\
        ScipyDifferentialEvolution              & 390 & 0.765 & 0.087 \\
        NLopt.GN\_ESCH                          & 386 & 0.757 & 0.059 \\
        ParallelPSOKernel                       & 375 & 0.735 & 0.014 \\
        ParallelSyncPSOKernel                   & 366 & 0.718 & 0.033 \\
        NLopt.GN\_DIRECT                        & 320 & 0.627 & 0.068 \\
        SerialPSO                               & 309 & 0.606 & 0.010 \\
        \bottomrule
    \end{tabular*}
\end{table}

\begin{figure}[!htbp]
    \centering
    \includegraphics[width=0.9\linewidth]{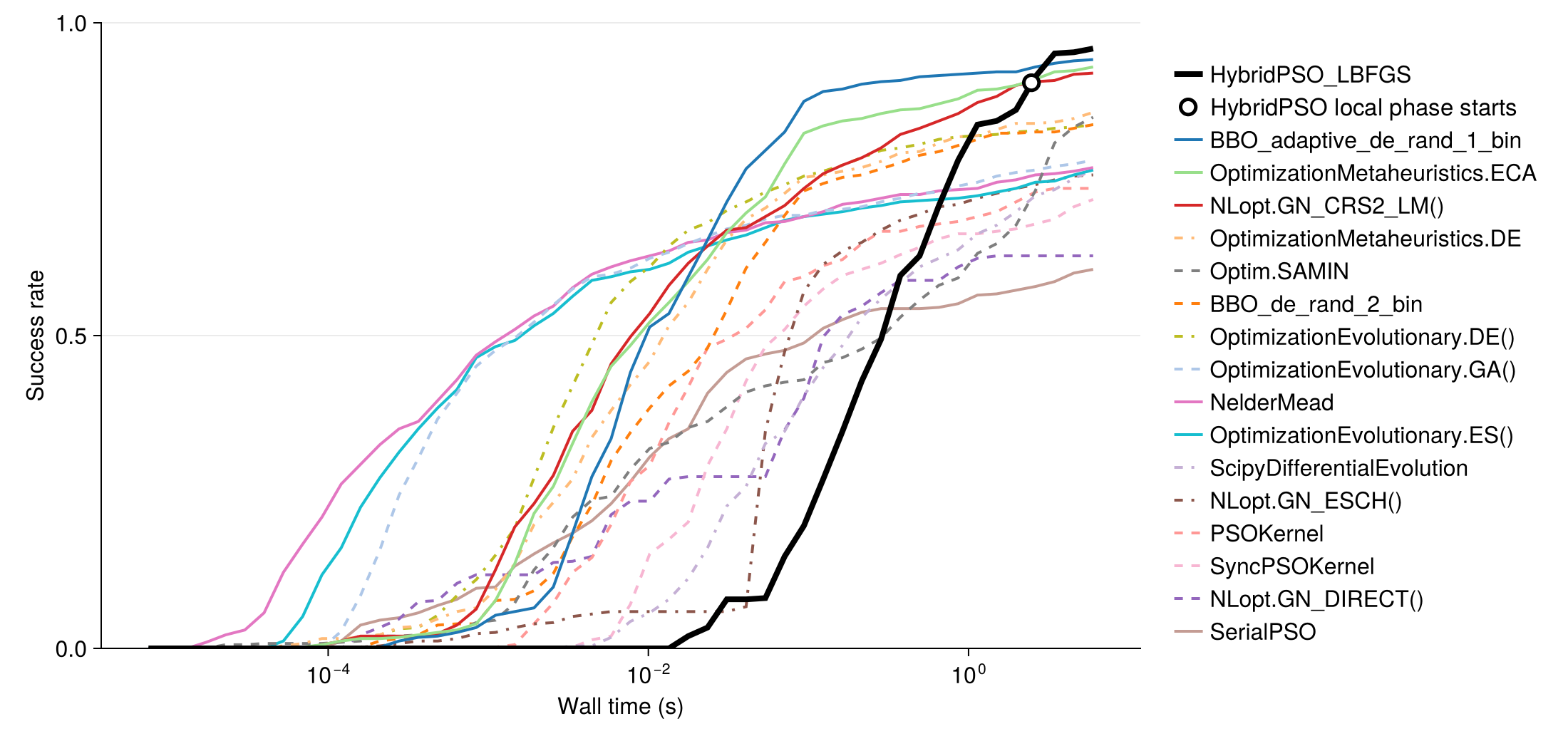}
    \caption{Fraction of the $510$ BBOB problems ($17$ GPU-compatible
    functions, $D \in \{3,5,10\}$, $10$ trials, $\Delta f=10^{-6}$) solved
    by each time $T$, with $6\,\mathrm{s}$ per problem and a restart from a
    fresh random start after each failed run. HybridPSO-L-BFGS is the thick
    black line; the legend is ordered by the final fraction. The circle, at
    $2.47\,\mathrm{s}$, is the median time at which the local phase (L-BFGS)
    of the hybrid first starts, in the trials its swarm has not solved by
    then. L-BFGS solves $19$ of the $489$ problems and the swarm $470$, some
    of them after the circle.}
    \label{fig: bbob_wall}
\end{figure}

\paragraph{Results}
Table~\ref{tab: bbob_success} and Figure~\ref{fig: bbob_wall} report the
results. With $510$ problems per optimizer, the standard error of a fraction
is at most about $0.02$. The hybrid solves $489$ of the $510$ problems,
against $480$ for \texttt{BBO\_adaptive\_de\_rand\_1\_bin}, $474$ for
\texttt{OptimizationMetaheuristics.ECA} and $469$ for
\texttt{NLopt.GN\_CRS2\_LM}. In this run alone the margin over adaptive
differential evolution is about $1.3$ standard errors, but an earlier full run at the same settings gave $488$ for the hybrid against $477$ for adaptive differential
evolution, and pooled over the two runs the margin is about two standard
errors. In all three full runs we made, including an earlier one with
$25{,}000$ particles ($486$ against $481$), the hybrid solved the most
problems.

The standard GPU swarms, \texttt{ParallelSyncPSOKernel} and
\texttt{ParallelPSOKernel}, solve $366$ and $375$ problems with the same
number of particles. \Cref{section: ablation} shows that the difference
comes from converging the personal bests within their basins, by refinement
in the global phase or by L-BFGS in the local phase. Raising the population
of adaptive differential evolution from its default of $50$ to $100$, $200$
or $500$ lowered its count to $442$, $438$ and $404$, so we report the
default. On the problems it solves, the hybrid has a median time of
$254\,\mathrm{ms}$, against $8\,\mathrm{ms}$ for
\texttt{BBO\_adaptive\_de\_rand\_1\_bin} and $6\,\mathrm{ms}$ for
\texttt{NLopt.GN\_CRS2\_LM}. The CPU methods solve the easy problems within milliseconds and
then stall (\cref{fig: bbob_wall}), while the hybrid keeps solving
problems after about $1\,\mathrm{s}$, and by the end of the budget it has
solved more of them than any CPU method.

\needlines{4}
\subsection{Ablations: swarm, refinement and gradients} \label{section: ablation}

\paragraph{Swarm and gradients}
The first controls use the standard update (\ref{eq:pso_v}), so they measure
what the gradients add to a swarm that does nothing to keep its starts
apart. With the same $50{,}000$ starts, $K = 50$, $M = 10$, box and
threshold (Table~\ref{tab: bbob_controls}, $N_{\mathrm{eff}} = 255$,
standard error about $0.03$), the hybrid with $T = 0$ swarm iterations, that
is, multi-start L-BFGS from uniform samples, attains $0.635$ on the GPU and
$0.631$ with the same kernel on the CPU backend. The two backends agree
function by function and in the outcomes of the local solves, and the GPU is
$11\times$ faster. Ten swarm iterations raise the rate to $0.686$ and a
hundred to $0.816$, while the swarm phase costs at most $10\,\mathrm{ms}$.
Most of the gain is on multimodal functions, where uniform starts rarely land
in the global basin: f3 rises from $0.47$ to $1.00$, f6 from $0.67$ to
$1.00$, and f16--f18, which multi-start never solves, reach $0.33$--$0.53$.
With the standard swarm, the gradients thus account for most of the success.
Two functions move the other way: f12 falls from $1.00$ to $0.93$ and f13
from $0.67$ to $0.53$.

\paragraph{Refinement and L-BFGS}
With the competitive swarm the balance shifts toward the swarm: in
\cref{section: bbob}, the swarm phase of the hybrid reaches the target in
$470$ of the $489$ problems the hybrid solves, and L-BFGS in $19$. To
separate refinement from the L-BFGS phase, we ran the competitive swarm with
refinement on and off, each alone and followed by L-BFGS ($K = 100$ after
$2{,}000$ swarm iterations), under the protocol of \cref{section: bbob}
(Table~\ref{tab: bbob_refine}). Both converge the personal bests within their basins, L-BFGS with gradients and
refinement with extra evaluations of $f$.

Without refinement, the competitive swarm solves $315$ problems, fewer than
the $366$ of the standard swarm. It keeps its particles spread out, so it finds the
right basin but converges slowly inside it: on the smooth, ill-conditioned
functions f8, f9, f11 and f12 it reaches the target in only $9$ of $120$
trials. L-BFGS from its personal bests solves all $120$ and raises the count
to $441$.

Refinement does this convergence inside the global phase, without gradients.
Its trial points are built from differences between personal bests, so its
steps shrink as the swarm contracts, and the personal bests converge within
their basins. With refinement, the swarm alone solves f8, f9, f11 and f12 in
every trial and $490$ problems in total. On BBOB it goes further than
L-BFGS: it solves f13, the sharp ridge, in every trial at every dimension,
where L-BFGS from the unrefined swarm solves none, as well as f18 at $D = 5$
($10$ of $10$ against $0$) and f19 at $D = 10$ ($10$ against $4$). These are nonsmooth or highly multimodal functions, on which gradients from
one start help little. With refinement on, the local phase still runs
but has less left to do, and the count with and without it is the same
within noise ($488$ against $490$). L-BFGS gains f18 at $D = 10$ ($4$ of $10$
against $0$ at $\Delta f = 10^{-6}$) and loses f19 at $D = 10$ ($4$ against
$10$), because the hybrid restarts with a new swarm after an L-BFGS phase
that misses.

Refinement is effective on BBOB because the functions take nanoseconds to evaluate, so its $n$ extra
evaluations per iteration are cheap. On B5, where each evaluation is an ODE solve, the competitive swarm alone ends at $J = 5149$ with refinement and $5342$
without after one hour, while the hybrid with Levenberg--Marquardt and
without refinement reaches $2926$ (\cref{section: biopredyn}).

\begin{table}[!htbp]
    \centering
    \caption{Controls on the $17$ GPU-compatible BBOB functions, pooled over
    $D \in \{3,5,10\}$, $5$ trials, $\Delta f = 10^{-6}$. Every row runs L-BFGS
    ($K = 50$, $M = 10$) from $50{,}000$ starts; $T$ is the number of swarm
    iterations before it. Times include the swarm phase and exclude
    compilation.}
    \label{tab: bbob_controls}
    \small
    \sisetup{table-format=1.3}
    \begin{tabular*}{\linewidth}{@{\extracolsep{\fill}}l l S S@{}}
        \toprule
        Method & Backend & {Success} & {Median time (s)} \\
        \midrule
        Multi-start L-BFGS ($T = 0$) & GPU             & 0.635 & 0.085 \\
        Multi-start L-BFGS ($T = 0$) & CPU, 12 threads & 0.631 & 0.951 \\
        HybridPSO-L-BFGS ($T = 10$)  & GPU             & 0.686 & 0.080 \\
        HybridPSO-L-BFGS ($T = 100$) & GPU             & 0.816 & 0.099 \\
        \bottomrule
    \end{tabular*}
\end{table}

\begin{table}[!htbp]
    \centering
    \caption{Problems solved out of $510$ by the competitive swarm with and
    without refinement, each alone and followed by L-BFGS, under the protocol
    of Table~\ref{tab: bbob_success} ($17$ functions, $D \in \{3,5,10\}$,
    $10$ trials, $6\,\mathrm{s}$ per problem with restarts, $50{,}000$
    particles), in runs separate from those of Table~\ref{tab: bbob_success}.
    Both targets are recorded in the same runs.}
    \label{tab: bbob_refine}
    \small
    \begin{tabular*}{\linewidth}{@{\extracolsep{\fill}}l l S[table-format=3.0] S[table-format=3.0]@{}}
        \toprule
        Refinement & Local phase & {$\Delta f = 10^{-6}$} & {$\Delta f = 10^{-8}$} \\
        \midrule
        off & none   & 315 & 282 \\
        off & L-BFGS & 441 & 441 \\
        on  & none   & 490 & 490 \\
        on  & L-BFGS (HybridPSO) & 488 & 484 \\
        \bottomrule
    \end{tabular*}
\end{table}

The drop on f13, the sharp ridge, is caused by the swarm. With the standard
update, the starts contract by $T = 100$ to a spread of about $10^{-3}$ away
from the optimum, and L-BFGS from them cannot follow the ridge
(\cref{app:bbob}). In the runs of Table~\ref{tab: bbob_refine}, the
competitive swarm solves f13 in every trial with refinement, and in none
without it.

\needlines{4}
\subsection{Behavior of the kernel-resident local search} \label{section: localsearch_eval}

\paragraph{Outcome of the local solves}
\Cref{alg:plbfgs} ends the search of each particle with a status
(Table~\ref{tab: bbob_status} in \cref{app:bbob}). Since a run requires only one successful
start, and the returned point is never worse than the best point of the
swarm, the status indicates which stopping rule was triggered rather than how
good the result is. The ill-conditioned functions f2, f11, f12 and f14 mostly
end in \textsc{MaxIters} and are nevertheless solved in nearly every run, while on the nonsmooth or rugged functions f6, f13, f15 and f16 most solves
end in \textsc{Failure}, because the line search finds no Strong Wolfe step
within its caps. No solve fails on f5, the linear slope, whose descent
directions run into the box.

\paragraph{Root-finding vs.\ objective local phase on one instance}
Table~\ref{tab: local_phase_proof} shows one instance of f8, the rotated
Rosenbrock function, which has a single minimum in a curved, ill-conditioned
valley, and on which \cref{section: rootfinding} predicts the root-finding
formulation to fail. SyncPSO and the hybrid with the rejected root-finding
local stage give the same residual, as both return the same point. The root-finder produced \texttt{NaN} on this valley, so its solve was discarded. The projected L-BFGS, started from the same
swarm, recovers the known optimum to $10^{-10}$.

\begin{table}[!htbp]
    \centering
    \caption{One instance of f8 (rotated Rosenbrock). The rejected
    root-finding local phase returns \texttt{NaN} and is discarded, so the
    hybrid falls back to the swarm's own best point. The projected L-BFGS from
    the same swarm recovers the optimum.}
    \label{tab: local_phase_proof}
    \small
    \begin{tabular*}{\linewidth}{@{\extracolsep{\fill}}lcc@{}}
        \toprule
        Method & $|f - f^{\star}|$ & Success \\
        \midrule
        SyncPSO (no L-BFGS)                        & $14.83$               & no \\
        Hybrid, root-finding local phase (rejected) & $14.83$               & no \\
        Hybrid, projected L-BFGS (this work)        & $1.18\times 10^{-10}$ & yes \\
        \bottomrule
    \end{tabular*}
\end{table}

\needlines{4}
\subsection{Scaling and sensitivity} \label{section: scaling}

\begin{figure}[!htbp]
    \centering
    \includegraphics[width=0.62\linewidth]{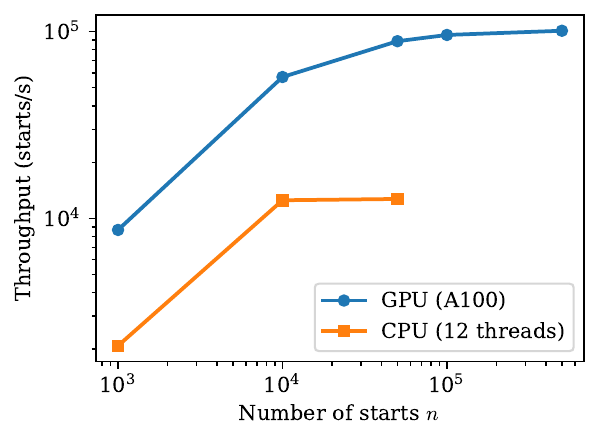}
    \caption{Throughput of the hybrid (starts per second) against the number
    of starts $n$, BBOB at $D = 10$, $T = 10$, $K = 50$, $M = 10$. GPU: one
    A100. CPU: the same kernel on $12$ threads.}
    \label{fig: scaling}
\end{figure}

\paragraph{Scaling with the number of starts}
For Figure~\ref{fig: scaling}, the hybrid is run at $D = 10$, $T = 10$,
$K = 50$, $M = 10$ with $n$ from $10^{3}$ to $5 \times 10^{5}$ starts on the
GPU, and the same kernel is run on $12$ CPU threads up to
$5 \times 10^{4}$ starts. On the GPU, throughput increases from
$8.7 \times 10^{3}$ starts per second at $n = 10^{3}$ to about $10^{5}$, at
which it levels off once $n$ exceeds $5 \times 10^{4}$, whereas the CPU
levels off at about $1.25 \times 10^{4}$ by $n = 10^{4}$. At
$n = 5 \times 10^{4}$ both backends reach the same success rate of $0.412$,
with the GPU being $7\times$ faster ($0.56\,\mathrm{s}$ against
$3.94\,\mathrm{s}$). The swarm phase takes less than $1\%$ of the runtime at
every $n$, amounting to $13\,\mathrm{ms}$ at $n = 5 \times 10^{5}$ against
$4.94\,\mathrm{s}$ of L-BFGS. Success grows slowly with $n$, from $0.333$ at
$10^{3}$ to $0.510$ at $5 \times 10^{5}$.

\begin{figure}[!htbp]
    \centering
    \includegraphics[width=0.64\linewidth]{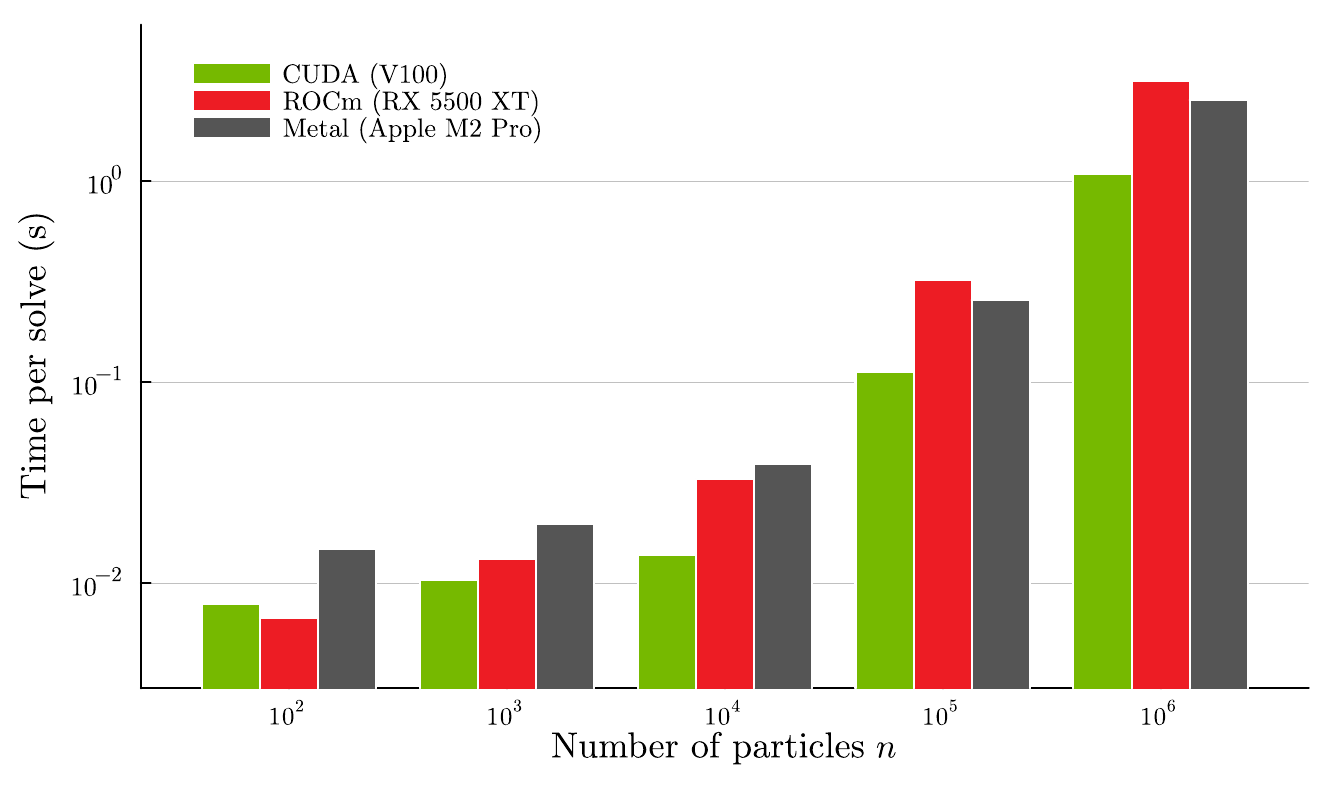}
    \caption{Time per solve of HybridPSO-L-BFGS on GPUs from three vendors,
    compiled from the same source through \texttt{KernelAbstractions.jl}.
    $10$-dimensional Rosenbrock in single precision, $T = 10$, $K = 50$,
    $M = 10$, median of five runs.}
    \label{fig: vendors}
\end{figure}

\paragraph{Portability across GPU vendors}
Through \texttt{KernelAbstractions.jl}, the same source runs unchanged on
GPUs from three vendors, using \texttt{CUDA.jl} on an NVIDIA V100,
\texttt{AMDGPU.jl} on an AMD Radeon RX~5500~XT, and \texttt{Metal.jl} on an
Apple M2~Pro. Figure~\ref{fig: vendors} reports the time of HybridPSO-L-BFGS
on the $10$-dimensional Rosenbrock function with $T = 10$, $K = 50$,
$M = 10$ and $n$ from $10^{2}$ to $10^{6}$ (median of five runs,
\texttt{ParallelParticleSwarms.jl} 1.6.4), in single precision, since Apple
GPUs do not support double precision. The trend is the same on all three
devices: the time grows slowly while the GPU is not yet fully occupied, and
from $n = 10^{5}$ to $10^{6}$ it grows by $9.6\times$, $9.8\times$ and
$9.9\times$, which is close to linear in $n$. At $n = 10^{6}$ a solve takes
$1.08\,\mathrm{s}$ on the V100, $3.15\,\mathrm{s}$ on the RX~5500~XT and
$2.54\,\mathrm{s}$ on the M2~Pro. As these are a data-centre card, a
consumer card and a laptop chip respectively, we attribute the differences
mainly to the hardware rather than to the backend. All of these runs use the
default ForwardDiff gradient, since Enzyme inside the kernel is still
experimental on the AMD and Apple backends.

\paragraph{Sensitivity to $M$ and $K$}
At $n = 5 \times 10^{4}$ and $T = 10$, pooled over $D \in \{3,5,10\}$, the
history length has little influence: for $M = 3, 5, 10, 20$ the success rate
is $0.654$, $0.673$, $0.686$ and $0.680$, a spread of about one standard
error, and $M = 20$ costs $47\%$ more L-BFGS time than $M = 10$. The
iteration cap is considerably more important, with success increasing from $0.392$ at
$K = 10$ to $0.569$ at $K = 25$ and $0.686$ at $K = 50$, but only to
$0.719$ at $K = 100$, for $1.6\times$ the time. These controls use $M = 10$
and $K = 50$, while the BBOB benchmark uses $K = 100$.

\paragraph{Choice of $n$ and $K$ for the benchmark}
All GPU swarms of the benchmark, the hybrid's included, use $50{,}000$
particles, and the hybrid uses $K = 100$. In a grid over $n$ and $K$ with the
standard update (Table~\ref{tab: tuning} in \cref{app:bbob}), $K = 300$ gives
the same success rate at this size ($0.841$ against $0.839$) and takes about
one and a half times as long.

\section{Conclusion and Future Work} \label{section: conclusion}

We presented a GPU hybrid global optimizer in which a particle swarm
supplies starting points for a local solver, with the kernels for both phases
generated from ordinary Julia code. For general objectives the local solver
is a projected L-BFGS with a Strong Wolfe line search that runs inside a GPU
thread; to our knowledge it is the first L-BFGS in the Julia ecosystem that
compiles into a GPU kernel, and it now ships as \texttt{SimpleLBFGS} in
\texttt{Optimization.jl}, with its line search in \texttt{LineSearch.jl}.
 The same kernel gives the same results on the
CPU backend, and the GPU runs it $7$ to $11\times$ faster.

On a Neural ODE at equal wall-clock time, the hybrid has the lowest median loss,
less than half that of the same swarm without the local phase. On the
$86$-parameter B5 model, the hybrid with Levenberg--Marquardt gets below the
published eSS fit in every one-hour run, as does adaptive differential
evolution, while the swarm alone stays well above it. On BBOB at
$6\,\mathrm{s}$ per problem, the hybrid with refinement solves the most
problems in each of our runs, $489$ of $510$ in the final one, against $480$
for adaptive differential evolution and about $370$ for the standard GPU
swarms. The gain over the standard swarms comes from converging the personal
bests within their basins: without refinement, L-BFGS raises the competitive
swarm from $315$ to $441$ solved problems, and refinement raises it to $490$ at
the cost of extra evaluations. Refinement is
worth enabling on cheap, rugged objectives such as BBOB, and not on the
inverse problems, where each evaluation is an ODE solve.

We designed the algorithm with the hardware in mind. Global optimizers are
usually judged by their convergence guarantees and asymptotic scaling, which
say little about how quickly a method finds a good solution on today's
hardware. In our method, the width of the swarm matches the parallelism of
the GPU, and the local search runs inside a kernel without allocation or
synchronization with the host. These results rely on this joint design of algorithm and implementation, and we expect a
similar approach to benefit other numerical methods.

\paragraph{Limitations}
The hybrid requires an objective that is differentiable by the chosen AD
backend and that compiles into a GPU kernel without allocation, which is the
main practical barrier to applying it to existing models. Its advantage is
largest when objective evaluations are expensive enough to occupy the GPU, and
on cheap low-dimensional problems a serial optimizer is often faster. The
number of swarm iterations and the use of refinement are currently chosen per
problem class, and we leave selecting them automatically during
the run to future work.

\FloatBarrier
\clearpage
\appendix

\section{Experimental environment} \label{app:env}

\begingroup\emergencystretch=6em
\paragraph{BioPreDyn-bench B5} The runs of \cref{section: biopredyn} are the
benchmark \texttt{PSOBioPreDyn} of SciMLBenchmarks.jl, on an AMD EPYC~9354 CPU
and an NVIDIA Tesla V100-PCIE-32GB GPU. They used Julia 1.13.5, \texttt{ParallelParticleSwarms.jl}
1.6.5 (commit \texttt{c4b5cba}), \texttt{DiffEqGPU.jl} 3.18.0,
\texttt{CUDA.jl} 5.11.3, \texttt{KernelAbstractions.jl} 0.9.42,
\texttt{LeastSquaresOptim.jl} 0.8.10, \texttt{ForwardDiff.jl} 1.5.1,
\texttt{OptimizationBBO} 0.4.11 (\texttt{BlackBoxOptim.jl} 0.6.12),
\texttt{OptimizationNLopt} 0.3.16 (\texttt{NLopt.jl} 1.2.1) and
\texttt{OrdinaryDiffEqRosenbrock} 2.7.1.

\paragraph{BBOB comparison} The runs of Tables~\ref{tab: bbob_success}
and~\ref{tab: bbob_refine} and Figure~\ref{fig: bbob_wall} are the benchmark
\texttt{PSOGlobal\-Optimization} of SciMLBenchmarks.jl, on the same type of
machine. They used Julia 1.12.7,
\texttt{ParallelParticleSwarms.jl} 1.6.5 (commit \texttt{c4b5cba}),
\texttt{LineSearch.jl} 0.1.20, \texttt{SimpleOptimization.jl} 2.0.2,
\texttt{CUDA.jl} 6.2.2, \texttt{KernelAbstractions.jl} 0.9.48 and Enzyme
0.13.220, with baselines from \texttt{BlackBoxOptim.jl} 0.6.12,
\texttt{NLopt.jl} 1.2.1, \texttt{Metaheuristics.jl} 3.6.1,
\texttt{Evolutionary.jl} 0.12.3, \texttt{Optim.jl} 2.3.2 and
\texttt{OptimizationSciPy} 0.4.12. Julia had $58$ threads, and the baselines
evaluate one point at a time.

\paragraph{Neural ODE} The runs of \cref{section: nnode} used the same type of
machine, with Julia 1.12.7, \texttt{ParallelParticleSwarms.jl} 1.6.4,
\texttt{DiffEqGPU.jl} 3.21.1, \texttt{CUDA.jl} 6.2.2,
\texttt{KernelAbstractions.jl} 0.9.42, \texttt{OrdinaryDiffEq.jl} 7.8.1,
\texttt{SciMLSensitivity.jl} 7.119.7, \texttt{SimpleChains.jl} 0.4.8,
\texttt{Optimisers.jl} 0.4.9, \texttt{OptimizationOptimJL} 0.4.21,
\texttt{OptimizationBBO} 0.4.12 and \texttt{OptimizationNLopt} 0.3.18.

\paragraph{Colab runs} The controls of Table~\ref{tab: bbob_controls} and the
local-solve, tuning, scaling and sensitivity runs used a Google Colab node
with one NVIDIA A100-SXM4-80GB and $12$ CPU threads, with a discarded warm-up
run.

Version 1.8.0 of \texttt{ParallelParticleSwarms.jl} is the release that
contains the competitive swarm of commit \texttt{c4b5cba}.
\par\endgroup

\section{Details of the swarm and the line search} \label{app:details}

\paragraph{Differential-evolution parameters}
For every trial of (\ref{eq:de_trial}), $F$ and $C_r$ are redrawn from the
bimodal Cauchy distributions of the adaptive differential evolution in
\texttt{BlackBoxOptim.jl} \cite{Feldt2018}, both with scale $0.1$. $F$ is
centered at $0.65$ or $1$ and $C_r$ at $0.1$ or $0.95$, with equal
probability. A draw is repeated until it is positive and then capped at $1$.

\paragraph{Pairing inside the kernel}
For the competitive update, the host draws eight 32-bit keys per iteration,
which define a Feistel permutation of $\{0, \ldots, n-1\}$ restricted to that
range by cycle walking \cite{black2002ciphers}. The particles at positions
$2k$ and $2k+1$ under this permutation are partners, and each thread finds its
partner by evaluating the permutation and its inverse.

\paragraph{Line search}
\Cref{alg:wolfe} gives the Strong Wolfe line search of
\cref{section: local_phase} with its fixed iteration caps.

\begin{algorithm}[!htbp]
\caption{\textsc{StrongWolfe}: line search with fixed iteration caps}
\label{alg:wolfe}
{\small
\begin{algorithmic}[1]
\Require $\phi(\alpha) = f(x + \alpha p)$ and its slope $\phi'(\alpha)$,
    evaluated together in one pass; step cap $\bar\alpha$; constants
    $c_1 < c_2$; caps $N_b$, $N_z$
\Ensure step $\alpha$ and a flag ok, true iff $\alpha$ satisfies
    (\ref{eq:armijo}) and either (\ref{eq:curv}) or $\alpha = \bar\alpha$
\State $\alpha_0 \gets 0$; \ $\alpha_1 \gets \min(1, \bar\alpha)$
\For{$i = 1$ to $N_b$} \Comment{bracketing}
    \State \textbf{if} $\phi(\alpha_i) > \phi(0) + c_1 \alpha_i \phi'(0)$ \textbf{or} $\bigl(i > 1$ \textbf{and} $\phi(\alpha_i) \ge \phi(\alpha_{i-1})\bigr)$ \textbf{then} \Return \textsc{Zoom}$(\alpha_{i-1}, \alpha_i)$
    \State \textbf{if} $|\phi'(\alpha_i)| \le c_2\, |\phi'(0)|$ \textbf{then} \Return $(\alpha_i, \text{true})$ \Comment{(\ref{eq:armijo}) and (\ref{eq:curv}) both hold}
    \State \textbf{if} $\phi'(\alpha_i) \ge 0$ \textbf{then} \Return \textsc{Zoom}$(\alpha_i, \alpha_{i-1})$ \Comment{overshot a minimum}
    \State \textbf{if} $\alpha_i = \bar\alpha$ \textbf{then} \Return $(\alpha_i, \text{true})$ \Comment{blocked by the box; (\ref{eq:armijo}) holds}
    \State $\alpha_{i+1} \gets \min(2\alpha_i, \bar\alpha)$
\EndFor
\State \Return $(\alpha_{N_b}, \text{false})$
\Statex
\Function{Zoom}{$\alpha_{lo}, \alpha_{hi}$} \Comment{$\alpha_{lo}$ satisfies (\ref{eq:armijo}) and has the lower $\phi$}
    \For{$j = 1$ to $N_z$}
        \State $\alpha \gets$ minimizer of the cubic interpolating $\phi, \phi'$ at $\alpha_{lo}, \alpha_{hi}$ (bisection if it is degenerate), kept at least $1\%$ of $|\alpha_{hi} - \alpha_{lo}|$ away from both ends
        \If{$\phi(\alpha) > \phi(0) + c_1 \alpha \phi'(0)$ \textbf{or} $\phi(\alpha) \ge \phi(\alpha_{lo})$}
            \State $\alpha_{hi} \gets \alpha$
        \Else
            \State \textbf{if} $|\phi'(\alpha)| \le c_2\, |\phi'(0)|$ \textbf{then} \Return $(\alpha, \text{true})$
            \State \textbf{if} $\phi'(\alpha)\,(\alpha_{hi} - \alpha_{lo}) \ge 0$ \textbf{then} $\alpha_{hi} \gets \alpha_{lo}$
            \State $\alpha_{lo} \gets \alpha$
        \EndIf
    \EndFor
    \State \Return $(\alpha_{lo}, \text{false})$
\EndFunction
\end{algorithmic}
}
\end{algorithm}

\FloatBarrier
\section{Numerical details of the B5 cost} \label{app:b5}

The $10$ experiments are integrated with the adaptive \texttt{GPUTsit5} of
\texttt{DiffEqGPU.jl} at
$\mathrm{reltol} = \mathrm{abstol} = 10^{-6}$; a solve whose step falls below
$10^{-10}$, or that has not reached $t = 30\,\mathrm{h}$ after $10^{4}$
steps, gets the cost $10^{20}$. The CPU benchmark uses
$\mathrm{abstol} = 10^{-3}$, but at that tolerance \texttt{GPUTsit5} deviates
from the tight-tolerance solution by up to $0.17$, more than the noise in the
data. The cost at the nominal parameters, the
starting point and five uniform random points agrees with \texttt{Rodas5P} at
$\mathrm{reltol} = 10^{-10}$, $\mathrm{abstol} = 10^{-12}$ to within $0.02$.
The Hill function $\max(x,0)^n$ is written as
$\exp(n \log \max(x, 10^{-300}))$, so that its derivative in $n$ is $0$
rather than \texttt{NaN} at $x = 0$, where most states start.

\section{Additional BBOB results} \label{app:bbob}

\begin{figure}[!htbp]
    \centering
    \includegraphics[width=\linewidth]{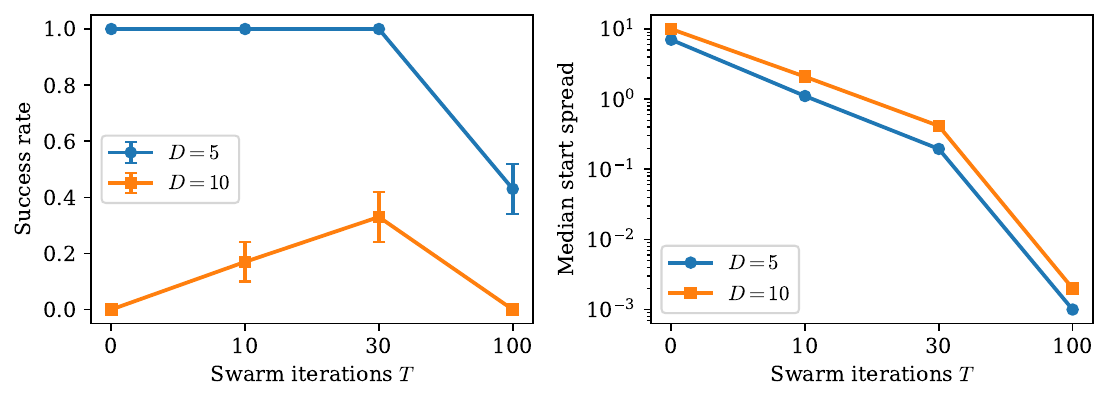}
    \caption{f13 (sharp ridge): success rate (left, error bars one standard
    error) and median spread of the L-BFGS starts (right, log scale) against
    the number of swarm iterations $T$, $30$ trials per point.}
    \label{fig: f13_collapse}
\end{figure}

\paragraph{Swarm collapse on f13}
With the standard update, the drop on f13 is caused by the swarm and not by
the kink in the objective, as L-BFGS still makes progress from almost every
start.
With $30$ trials per point, success at $D = 5$ remains at $1.00$ up to
$T = 30$ and falls to $0.43$ at $T = 100$, while at $D = 10$ it peaks at
$0.33$ at $T = 30$ and falls to $0$ (Figure~\ref{fig: f13_collapse}). By
$T = 100$ the median spread of the starts has shrunk to about $10^{-3}$,
around a point at distance $0.14$ ($D = 5$) or $1.15$ ($D = 10$) from the
optimum, and the multi-start reduces to a single local search which cannot
follow the ridge within $K = 50$ iterations, so with the standard update an
intermediate swarm budget is best on this function. The competitive swarm
attracts no particle toward a single global best, and refinement keeps moving
the personal bests; in the runs of Table~\ref{tab: bbob_refine}, it solves
f13 in every trial at every dimension with refinement, and in none without
it.

\paragraph{Outcome of the local solves}
Table~\ref{tab: bbob_status} gives the fraction of local solves that end in
each status of \cref{alg:plbfgs}, which \cref{section: localsearch_eval}
discusses.

\begin{table}[!htbp]
    \centering
    \caption{Fraction of the $50{,}000$ local solves ending in each status of
    \cref{alg:plbfgs} on the GPU, without a swarm phase ($T = 0$) and after
    $100$ iterations of the standard swarm, averaged over $D \in \{3,5,10\}$
    and $5$ trials.}
    \label{tab: bbob_status}
    \small
    \sisetup{table-format=1.3}
    \begin{tabular*}{\linewidth}{@{\extracolsep{\fill}}l S S S S S S@{}}
        \toprule
        & \multicolumn{3}{c}{$T = 0$} & \multicolumn{3}{c}{$T = 100$} \\
        \cmidrule(lr){2-4} \cmidrule(lr){5-7}
        Function & {\textsc{Succ.}} & {\textsc{MaxIt.}} & {\textsc{Fail.}}
                 & {\textsc{Succ.}} & {\textsc{MaxIt.}} & {\textsc{Fail.}} \\
        \midrule
        f1  & 1.000 & 0.000 & 0.000 & 1.000 & 0.000 & 0.000 \\
        f2  & 0.027 & 0.740 & 0.233 & 0.061 & 0.574 & 0.365 \\
        f3  & 0.453 & 0.020 & 0.527 & 0.216 & 0.039 & 0.745 \\
        f5  & 1.000 & 0.000 & 0.000 & 1.000 & 0.000 & 0.000 \\
        f6  & 0.072 & 0.070 & 0.858 & 0.143 & 0.039 & 0.817 \\
        f8  & 0.490 & 0.405 & 0.106 & 0.741 & 0.175 & 0.083 \\
        f9  & 0.439 & 0.448 & 0.114 & 0.694 & 0.254 & 0.052 \\
        f11 & 0.024 & 0.775 & 0.201 & 0.060 & 0.689 & 0.251 \\
        f12 & 0.058 & 0.741 & 0.201 & 0.209 & 0.556 & 0.235 \\
        f13 & 0.000 & 0.513 & 0.487 & 0.000 & 0.001 & 0.999 \\
        f14 & 0.000 & 0.626 & 0.374 & 0.000 & 0.630 & 0.370 \\
        f15 & 0.363 & 0.021 & 0.616 & 0.284 & 0.014 & 0.702 \\
        f16 & 0.001 & 0.117 & 0.881 & 0.277 & 0.139 & 0.585 \\
        f17 & 0.545 & 0.282 & 0.173 & 0.526 & 0.237 & 0.238 \\
        f18 & 0.409 & 0.315 & 0.276 & 0.545 & 0.324 & 0.131 \\
        f19 & 0.137 & 0.318 & 0.544 & 0.416 & 0.485 & 0.099 \\
        f20 & 0.647 & 0.228 & 0.125 & 0.929 & 0.002 & 0.069 \\
        \bottomrule
    \end{tabular*}
\end{table}

\paragraph{Tuning grid for $n$ and $K$}
Table~\ref{tab: tuning} varies the number of particles $n$ and the iteration
cap $K$, with $T = 100$ swarm iterations. Once $n$ is at least $25{,}000$,
increasing $K$ from $100$ to $300$ changes success by at most $0.02$, about
one standard error, and increasing the number of particles from $25{,}000$
to $50{,}000$ does not help either. This grid was run with the standard
update, for which $n = 50{,}000$ with $K = 100$ performs as well as
$K = 300$ ($0.839$ against $0.841$) in two thirds of the time ($0.233$
against $0.343\,\mathrm{s}$ per run), and for this reason all GPU
swarms of the benchmark, the hybrid's included, use $50{,}000$ particles
with $K = 100$.

\begin{table}[!htbp]
    \centering
    \caption{Tuning grid for the hybrid on the $17$ GPU-compatible BBOB
    functions, pooled over $D \in \{3,5,10\}$, with $T = 100$ swarm
    iterations and $510$ runs per cell, on one NVIDIA A100. Success rate and
    mean time per run.}
    \label{tab: tuning}
    \small
    \sisetup{table-format=1.3}
    \begin{tabular*}{\linewidth}{@{\extracolsep{\fill}}r S S S S S S@{}}
        \toprule
        & \multicolumn{2}{c}{$K = 50$} & \multicolumn{2}{c}{$K = 100$} & \multicolumn{2}{c}{$K = 300$} \\
        \cmidrule(lr){2-3} \cmidrule(lr){4-5} \cmidrule(lr){6-7}
        $n$ & {Success} & {Time (s)} & {Success} & {Time (s)} & {Success} & {Time (s)} \\
        \midrule
        $5{,}000$   & 0.704 & 0.058 & 0.735 & 0.075 & 0.776 & 0.105 \\
        $10{,}000$  & 0.755 & 0.062 & 0.788 & 0.084 & 0.796 & 0.120 \\
        $25{,}000$  & 0.771 & 0.091 & 0.822 & 0.124 & 0.822 & 0.184 \\
        $50{,}000$  & 0.796 & 0.172 & 0.839 & 0.233 & 0.841 & 0.343 \\
        $100{,}000$ & 0.804 & 0.323 & 0.829 & 0.446 & 0.849 & 0.672 \\
        \bottomrule
    \end{tabular*}
\end{table}

\FloatBarrier

\section*{Acknowledgments}

We thank Vaibhav Kumar Dixit, Avik Pal and Julian Samaroo for their
contributions to an early version of this work.

The authors acknowledge the MIT SuperCloud and Lincoln Laboratory Supercomputing Center for providing HPC
resources that have contributed to the research results reported
within this paper. This material is based upon work supported
by the National Science Foundation under grant no. OAC1835443, grant no. SII-2029670, grant no. ECCS-2029670,
grant no. OAC-2103804, and grant no. PHY-2021825. We
also gratefully acknowledge the U.S. Agency for International
Development through Penn State for grant no. S002283-USAID.
The information, data, or work presented herein was funded
in part by the Advanced Research Projects Agency-Energy
(ARPA-E), U.S. Department of Energy, under Award Number
DE-AR0001211 and DE-AR0001222. The views
and opinions of authors expressed herein do not necessarily
state or reflect those of the United States Government or any
agency thereof. This research was funded by DARPA under agreements HR00112090067. This material was supported by The Research
Council of Norway and Equinor ASA through Research Council
project ``308817 - Digital wells for optimal production and
drainage''. Research was sponsored by the United States Air
Force Research Laboratory and the United States Air Force
Artificial Intelligence Accelerator and was accomplished under
Cooperative Agreement Number FA8750-19-2-1000. The views
and conclusions contained in this document are those of the
authors and should not be interpreted as representing the official
policies, either expressed or implied, of the United States
Air Force or the U.S. Government. The U.S. Government is
authorized to reproduce and distribute reprints for Government
purposes notwithstanding any copyright notation herein.

The authors used generative AI tools, including Claude Code (Anthropic), to
assist with drafting and editing the text, searching the literature, and
developing and debugging code. The research ideas, the method and the design
of the experiments are the authors' own. The authors reviewed all content and
take full responsibility for it.

\bibliographystyle{siamplain}
\bibliography{gpu_hybrid_pso}
\end{document}